\documentclass[12pt]{JHEP3}

\usepackage{amsmath,epsfig}
\usepackage{amssymb,amsfonts}
\usepackage{latexsym}
\usepackage{slashed}
\usepackage{cancel}
\usepackage{overpic}
\usepackage{subcaption}

\usepackage{graphicx}
\usepackage{xcolor}
\let\normalcolor\relax
 \usepackage{ae}
 \usepackage{aecompl}
\usepackage{epstopdf}
\usepackage{epsfig}
\usepackage{tikz}

\relax
\renewcommand{\theequation}{\arabic{section}.\arabic{equation}}

\def\be{\begin{equation}}
\def\ee{\end{equation}}

\newcommand{\<}{\langle}
\renewcommand{\>}{\rangle}
\newcommand{\de}{\partial}
\newcommand{\bear}{\begin{eqnarray}}
\newcommand{\bea}{\begin{eqnarray}}
\newcommand{\eear}{\end{eqnarray}}
\newcommand{\eea}{\end{eqnarray}}
\def\hri#1#2{\href{http://arxiv.org/abs/#1}{[ArXiv:#1]#2}}
\def\hre#1#2{\href{http://arxiv.org/abs/#1/#2}{[ArXiv:#1/#2]}}

\newbox\pippobox

\def\II{\relax{\rm I\kern-.18em I}}

\def\r{\rho}

\def\pa{\partial}

\def\sp{\;\;\;,\;\;\;}

\def\f{\varphi}

\def\a{\alpha}

\def\f{\varphi}

\def\hri#1#2{\href{http://arxiv.org/abs/#1}{[ArXiv:#1]#2}}
\def\hre#1#2{\href{http://arxiv.org/abs/#1/#2}{[ArXiv:#1/#2]}}
\def\hrj#1#2{\href{https://doi.org/#1}{#2}}

\makeatletter
\renewcommand{\intJlink}[2]{\rule{0pt}{0pt}\bgroup\let~\H@tilde
  \if@hyper\ifpddf
     \def\hash{}%
     \pdfstartlink attr{/Border [0 0 0]} goto name{#1}%
     \color[cmyk]{.9,.9,0,0}%
  \else
     \noexpand%
  \fi\fi
  {#2}\rule{0pt}{0pt}\egroup
  \if@hyper\ifpddf
     \pdfendlink
  \else
  \fi\fi}
\renewcommand{\href}[2]{\rule{0pt}{0pt}\bgroup\let~\H@tilde
  \if@hyper\ifpddf
     \def\hash{}%
     \pdfstartlink attr{/Border [0 0 0]}
        user{/Subtype /Link /A << /S /URI /URI (#1) >>}%
     \color[cmyk]{.9,.9,0,0}%
  \else
     \noexpand%
  \fi\fi
  {#2}\rule{0pt}{0pt}\egroup
  \if@hyper\ifpddf
     \pdfendlink
  \else
  \fi\fi}
\makeatother

\title{Holographic correlators, contact terms and the pole expansion}

\author{E. Kiritsis$^{a, b}$ , F. Nitti$^b$, J.L. Raymond$^b$
	~\\

$^a$ \href{http://hep.physics.uoc.gr}{Crete Center for Theoretical Physics}, Institute for Theoretical and Computational Physics,
Department of Physics,
University of Crete, Heraklion, Greece
~\\	
$^b$ \href{https://apc.u-paris.fr/}{Universit\'e Paris Cit\' e, CNRS, Astroparticule et Cosmologie}, F-75013 Paris, France.
~\\

}

\preprint{CCTP-2026-21 \\ ITCP-2026-21}

\abstract{We present  a method for  expressing    holographic momentum-space two-point  functions  in terms of a finite number of contact terms plus a convergent series over poles. UV divergences appear only in the  contact terms, and are absorbed by the usual holographic renormalization.  The series over poles is convergent,  unambiguous, and  scheme-independent. It gives the complete non-local part of the correlator, and can be computed independently of the  contact terms. It  can be easily continued to Minkowski signature and  transformed to coordinate space. This method  has a strong advantage  over the standard one in the numerical computation of the correlator in holographic theories with a discrete spectrum.  By expanding the correlator around zero-momentum we obtain an infinite number of sum rules that relate spectral data to integrals of the functions entering the background solution. We carry out  this programme  in the paradigmatic case of the correlation function of the topological density operator in five-dimensional (phenomenological) holographic duals of 4d Yang-Mills theory.}

\begin{document}

\maketitle 


\begin{flushright}
	{\em In memory  of our dear friend and collaborator Umut G\"ursoy}
	
\end{flushright}

\section{Introduction, Summary and Discussion}

Thanks to the gauge/gravity duality, one can use geometry to   describe non-perturbative features of certain quantum field theories (QFTs) in the strong coupling, large $N$  regime. While this is doubtlessly true for supersymmetric  QFTs which can be obtained as limits of string theory, it has been long suggested that holography may give a quantitative handle on non-perturbative QCD, if one  is willing to replace formal top-down derivations  with bottom-up, phenomenological  model building. One can then go a long way in reproducing results which are obtained on the lattice, using holographic models with relatively few phenomenological parameters \cite{ihqcd,data-paper}.

The holographic approach is not merely intended to reproduce  lattice results: rather, it is complementary to lattice and perturbative QCD as it can tackle situations which are out of reach of these methods, like out of equilibrium dynamics at finite,  but not parametrically large, temperatures and chemical potentials. With this idea in mind, it is still crucial to validate holographic models on observables in  regimes where other methods are reliable: in particular equilibrium physics and spectral properties (glueball and meson masses and decay constants), which can be computed on the lattice.

It is therefore crucial, when calculating results from holography, to cast them in a form which is easily comparable with lattice calculations. Although this is sometimes straightforward (e.g. one can easily compare glueball and meson spectra), at times this requires extra care. This is the case for example when one wants to compare full  correlation functions obtained from holography, with the corresponding Euclidean correlators computed on the lattice, in position or momentum space.

What makes the comparison difficult is the fact that, both on the lattice and in holography, correlation functions need to be renormalized and are scheme-dependent. One is then faced with the task of comparing the same quantity obtained with widely different regularization and renormalization schemes.

What is scheme-independent, on the other hand, are the spectral data for the tower of gauge-invariant excitations, i.e. masses and decay constants of physical states. In the large-$N$ limit, these states behave as free particles, as interactions are suppressed by powers of $N$. However, as it turns out,   correlators  are  determined by the spectrum only up to a finite number of (generically) scheme-dependent quantities ({\em contact terms}). These are typically ignored in holography since they only contribute to  correlators at coincident points. Nevertheless, they are crucial, as  they   contain very  physical information (about susceptibilities) and ignoring them makes  the holographic calculation  incompatible with phenomenology and lattice results.

A famous case where contact terms are important is the case of the two-point function of the instanton density in Yang-Mills (YM) theory. The topological density local  operator is defined as usual
\be\label{2-i}
q(x)= \frac{1}{8\pi^2}\textrm{tr} \left[F \wedge F\right] = \frac{1}{32\pi^2} \, \epsilon^{\mu\nu\rho\sigma} \textrm{tr} F_{\mu\nu} F_{\rho\sigma}.
\ee
and its integrated two-point function controls the topological susceptibility.

The topological susceptibility, $\chi$,  is the coefficient of the term in the vacuum energy,  $E(\theta)$,  that is proportional to $\theta^2$ at small $\theta$ or in the large $N$ limit.
\be
\chi={d^2 E(\theta)\over d\theta^2}=\int d^4x \langle q(x)q(0)\rangle_{E}
\label{1.2}\ee
where $E$ stands for the Euclidean correlator.
$\chi$ is known to be positive, \cite{Witten2,Veneziano, Witten,vicari}, as it is directly related to the mass-squared of the $\eta'$ particle. This is compatible with the statement that the minimum of the vacuum energy $E(\theta)$ is at $\theta=0$. This fact can be rigorously proven, \cite{VW}.

The fact that the topological susceptibility is given by the integrated Euclidean two-point function of the instanton density is posing an apparent puzzle. Reflection positivity, applied to the instanton-topological density operator
implies that the two-point function is negative definite. The reason is that in reflection positivity, one also includes a parity transformation and this changes the sign of the correlator. The question is: how is this compatible with the positivity of the  topological susceptibility, obtained from (\ref{1.2}). The answer is known for a long time, \cite{vicari} and is due to the fact that there are contact terms in the two-point function, that on the one hand, are not constrained by reflection positivity, but on the other hand, they change the sign of the integrated correlator.

In this work, we study the issues described above in   a paradigmatic example where the holographic calculation of  two-point functions needs extra care, namely the case of correlation functions of the topological density operator in (\ref{2-i}).
We  focus on  this operator for various reasons.  First, due to  the topological  nature of   $q(x)$, the  dynamics of the dual bulk  field (the bulk {\em axion}) is particularly simple. Second, the topological density and its source (the QCD $\theta$-angle) are at the center of many aspects of QCD phenomenology and have been widely discussed in holography \cite{witten,Oz,Son,casero,ihqcd,cs1,yuta1,yuta2,yuta3, Biga1,Arean,Biga2,Ahmad}. Third, the axial sector is the source of several non-perturbative observables (axial glueball masses, topological susceptibility) which can be computed  holographically \cite{data-paper} and on the lattice \cite{vicari, Elia2, BBR,  Elia}.
Finally, this term is one of the most important portals of the Standard Model to new physics via its couplings to axions, \cite{axion1,axion2}.

Holographic physics associated to instanton densities like $q$, has interesting properties beyond the direct interest in the  QCD $\theta$ angle. It has been observed, that bulk  axion solutions in confining holographic theories have sources near the asymptotically AdS boundary that are bounded above, \cite{yuta1,yuta2,yuta3,Ahmad}. This bound can be proved analytically, \cite{yuta1}, and it is unexpected from the QFT point of view. In this context the angle $\theta$ can take all real values, and despite the $2\pi$ periodicity of the theory, there is a non-trivial dependence of the spectrum of dyons and therefore the physics of confinement as $\theta$ runs the full real axis, \cite{thooft}.

It was observed in specific bottom up holographic theories that before this bound is reached the theory becomes unstable as the analogue of the lowest $0^{-+}$ glueball from the tower generated by the bulk axion, becomes tachyonic signaling that another phase of the theory must take over. However, such a phase is not visible in bottom-up theories. The expectation is that a condensation of bulk defects charged under the bulk axion, might play the role of the new phase, but this remains to be seen.
The bound on the source was also seen more recently in the case where the source is imaginary and the kinetic term is negative definite, \cite{Malda1,Iliesiu,KR,Shiu,Marolf}.

\subsection{Summary of results}

In holographic theories, the bulk field dual to $q(x^\mu)$ is an axion $a(x^\mu, r)$, where $r$ is the holographic direction\footnote{Here we are assuming a 5d gravity dual, but in top-down models the axion may arise  from a higher form field with indices along an internal manifold}. In the semiclassical, two-derivative gravity approximation,   the axion  has a shift-symmetric  5d action :
\be \label{r1}
S_a = -{N^2\over 2 \ell^3}\int   dr \int d^4x  \, \sqrt{g}\, Y (\de a)^2
\ee
where $g$ is the bulk metric determinant and the kinetic function $Y$  depends on  bulk fields other than the axion\footnote{The prefactor of $N^2$ (where $N$ is the number of colors of the dual gauge theory)  is added for convenience, for details of the $N$-counting see Section 2}.

Due to the shift symmetry, near an AdS-like UV boundary, the axion takes the form
\be \label{r2}
a(r, x) \simeq \alpha(x) + \ldots + r^4 \frac{Q(x) }{4 N^2 Y_0}
\ee
where $\alpha(x) $ and $Q(x)$ are the usual {\em source} and {\em vev } terms in the near-boundary expansion  (here written in a frame in which $r$ is the conformal coordinate in Poincar\'e-AdS) and $Y_0 \equiv Y(r=0)$.
 
Because of the pseudoscalar character of the dual operator $q(x)$, some care is needed when establishing the holographic dictionary: in the Euclidean signature, $q(x) \to - i q(x)$ (for $t\to i t_E$), and the boundary theta-term is imaginary:
\be \label{r3}
{\cal L}_{\theta} = - i \theta q(x)
\ee
As is standard in holography,  $\alpha(x)$ and $Q(x)$ are conjugate variables and a consistent choice of holographic  dictionary in the Euclidean signature is:
\be \label{r4}
 \alpha(x) = \theta(x)/N , \qquad Q(x) = -i \< q(x)\> N
\ee
where  $\theta(x)$ is a generalized space-dependent $\theta$-angle. Because in the Euclidean  $\theta$ is kept real and   the vev of  $q(x)$ is purely imaginary \cite{vicari}, the identification  (\ref{r4}) is consistent with the fact that $a(x,r)$ is kept as a real field in the Euclidean signature. As a consequence, if we denote by $G(x)$ the standard holographic two-point function obtained from (\ref{r1}), we have:
\be \label{r5}
\< q(x)q(0) \>  = - N^{-2} G(x)
\ee

The  goal of this work is to write the correlator  (\ref{r5}) in terms of the spectrum of massive states associated to the operator $q(x)$, i.e. the   states exchanged in the two-point function of $q(x^\mu)$: this is  the tower of pseudoscalar, $0^{-+}$   glueballs, and it is realized holographically as the set of normalizable fluctuations of the  axion field above the background 5d spacetime. We will consider theories in the Improved Holographic QCD class \cite{ihqcd}, in which the spectrum is discrete.

We shall ask the following questions: to what extent  can  one reconstruct the full $\<qq\>$ two-point function  from the spectral data (poles and residues)? And if one cannot, what other data is needed and how does it enter physical observables?

Our main result will be an expression which gives  the holographic two-point function of $q(x)$  in terms of:
\begin{enumerate}
	\item A scheme-independent, convergent series over a discrete tower of poles, whose positions and residues are computable unambiguously in the holographic theory
	\item A finite set of contact terms governed by coefficients which are (generically) scheme dependent.
\end{enumerate}

The holographic theory gives a direct way to compute and renormalize the contact terms.
We show that the scheme dependence   can be fixed in terms of a finite number of specific observables (the lowest moments of the correlation function). An exception to this scheme-dependence is the topological susceptibility: in holography,  the  counterterm eliminating  the zero-momentum divergence in the two-point function of a scalar operator of dimension $\Delta $ is  proportional to $\Delta-4$ and  it vanishes for a dimension-$4$ operator such as the topological density . Moreover, any finite counterterm contributing to the susceptibility  would violate the  shift symmetry of the corresponding bulk field, which is exact in the semiclassical gravity approximation.


To state  the problem more precisely,  recall that QCD-like theories are expected to have a discrete  spectrum of pseudoscalar glueballs. Therefore,  the momentum-space correlation function $\< q(k) q(-k)\>$ has isolated  poles at the masses $- m^2_n$ of the pseudoscalar glueball states.

In particular, given the poles and their residues corresponding to the pseudoscalar glueballs, one can try to reconstruct the correlator as an expansion of the form (up to contact terms):
\be \label{1}
\< q(k)q(-k) \>  = \sum_n {r_n \over {k^2 + m_n^2-i\epsilon}}.
\ee
This sum can be seen as the sum of free pseudoscalar particle propagators.  By reflection positivity, as we have discussed above, the residues $r_n$ should all be {\em negative} (they are positive in the case of a scalar operator). Indeed, this results from the relation (\ref{r5}), combined with  the fact (which we  show) that the pole residues of the momentum space holographic correlator $G(k)$  are all positive, provided the bulk field in question has positive kinetic term.

For holographic QFTs, and in the large-$N$ limit, the positions of the poles $m_n$ and the  coefficients $r_n$ can be computed from the gravity dual  \cite{IKP}.
However, the sum (\ref{1}) is ill-defined: in holographic theories with Regge-like glueball masses, $m_n^2 \sim n$,
and as we will see  $r_n\sim n^2$,  which makes the  series in equation (\ref{1})  diverge at any finite $k$, rendering such an expansion  meaningless,  as it stands.

In this paper, we will  show how to  express the momentum-space holographic  correlator as a finite number of contact terms plus a series over poles, in such a way that: 
\begin{enumerate}
	\item[a)] The contact terms and the non-local part of the correlator are obtained separately and independently of one another, and in such a way that the former depend only on the background solution, while the latter depends only on the spectral data (of normalizable bulk perturbations)
	\item[b)] The sum over poles is a convergent series  which  admits a well-defined distributional Fourier transform to position space. 
	\item[c)] We can connect these sums to real space properties of the correlator, and to its integrated  moments. This is important in order to connect the holographic results  to numerical calculations of correlator on the lattice. 
\end{enumerate}
As we will see, points a) and b) above are tightly connected: fixing the convergence of the sum requires  a  careful treatment   of the contact terms, which also  show how they enter  in    {\em physical} observables such as the topological susceptibility. 

More specifically, our results can be summarized as follows: 
\begin{enumerate}
\item We  show that the ill-defined series in equation (\ref{1}) is replaced by the following expression:
\be\label{r6}
\< q(k)q(-k) \>  = - N^{-2} \left[ C_0 + C_2\,k^2 + C_4 \, k^4 -  k^6 \sum_n {f_n^2 \over m_n^6(k^2 + m_n^2)}\right]
\ee
where all  the ingredients (the coefficients $C_i$, the  poles $m_n$ and the residues $f_n$) can  be computed holographically:
\begin{itemize}
	\item the coefficients $C_i$ are obtained via a recursive formula involving only the spatially homogeneous background solution on which the probe axion field fluctuations propagate (given in  equation (\ref{ct16})); In particular, $C_0$ gives the (finite) topological susceptibility.
	\item The poles $m_n^2$ are the eigenvalues associated to the tower of normalizable modes of the bulk axion field;
	\item The residues $f_n$ are obtained from the corresponding  normalizable  eigenfunctions   $a_n(r)$  evaluated at $r=0$ (see equation (\ref{res13})).
\end{itemize}

The expression (\ref{r6}) holds in Euclidean space, but it can be  straightforwardly rotated to Minkowski by adding the standard $i\epsilon $ prescriptions adapted to the Feynman, advanced or retarded correlator for timelike momenta  $k^2 <0$.

 In position space, the polynomial in $k^2$ appearing in equation (\ref{r6}) only contributes contact terms. This means that it is only the finite, unambiguous spectral sum which contributes to the two-point function at finite separation. As we stressed above, the contact terms are nevertheless important for the computation of the moments of the correlator (the topological susceptibility being the lowest moment). By Fourier-transforming the two-point function term by term, we obtain the expected configuration-space  result at  short but finite separation:
 \be \label{r6-i}
 \< q(x)q(0) \>  \sim - {1\over |x|^8}
 \ee
including the negative sign required by reflection positivity.

 \item Expanding  the  correlator around $k=0$ in powers of $k^2$,
  \be \label{r7}
  G(k)  = \sum_{p=0}^{+\infty} C_{2p} (k^2)^p ,
  \ee
 where $G(k)$ is the Fourier transform of $G(x)$ defined in \eqref{r5}.
 We show that all the expansion coefficients $C_{2p}$ are obtained via     the same recursive formula (\ref{ct16})  as multiple  integrals depending {\em only} on the background solution.  Apart from $C_2$ and $C_4$, which have to be renormalized, these integrals are all finite and scheme-independent.  This way, knowledge of the background solution is enough to compute all moments of the two-point function.

Furthermore,  comparing (\ref{r7}) and (\ref{r6}) gives rise to an infinity of sum rules, of the form
\be \label{r8}
C_{2p} = (-1)^p\sum_n {f_n^2 \over m_n^{2+2p}}  \qquad p\geq 3,
\ee
in which the left hand side is completely fixed in terms of the background solution, while the right hand side contains only information about the spectrum.

\item We compute numerically the two-point function in  a concrete  model based on a specific  5d Einstein-Axion-Dilaton gravity, in which we compare two methods for computing the two-point function: the usual holographic expression in terms of the bulk-to-boundary correlator, versus the spectral representation (\ref{r6}). Besides providing a numerical check of our analytic expressions, this comparison allows us to make an assessment of the practicality of the two methods in different situations. We will comment on this in the next subsection.

\end{enumerate}

\subsection{Discussion}

The expression (\ref{r6}) provides a method to compute holographic correlator as an alternative to the standard definition in terms of the bulk-to-boundary propagator: for the latter one solves the wave equation with non-normalizable UV boundary conditions for every $k$, while to compute (\ref{r6}) one only needs the discrete set of eigenvalues and normalizable eigenfunctions. In numerical calculations, expression (\ref{r6})  is much less costly, as one  can reach a high degree of precision at finite $k$, by truncating the sum at a large eigenvalue. In the case we analyze it does not cost much to obtain thousands or tens of thousands of terms, since the states reach the asymptotic behavior very fast. What is hard to obtain  is instead the very-large-$k$  behavior\footnote{For quantitative estimates of what ``large" and ``precision" mean in this context, the reader is referred to Section 6.}.

Notice that,  for finite $k$, the expression (\ref{r6})  can be easily continued to the Minkowski signature to obtain e.g. the retarded correlator (by using the free-field $i\epsilon$ prescription term by term), in a way which is complementary to the usual holographic recipe of imposing {\em in-falling}  boundary conditions on bulk modes: here the bulk eigenfunctions are  instead square-integrable. For flat space correlators, this is perhaps  not too interesting. However, the possibility of obtaining the holographic correlator in terms of a spectral sum over free propagators offers a clear advantage in time-dependent setups or when the state does not possess Poincar\'e symmetry.

Similar   considerations hold for configuration-space correlators, which are straightforward to obtain by Fourier-transforming equation (\ref{r6}) term by term analytically, and then truncating the sum to a large eigenvalue to obtain numerical estimates. The result is scheme-independent at finite separation, and can be directly compared with  configuration-space correlators obtained in Lattice QCD. In contrast, comparison against lattice results of  holographic correlation functions, obtained by the usual prescription, is rendered complicated by the need of UV regularization and subtraction, which are necessary both in holography and on the lattice, but they are hard to compare. In a similar manner, the sum rules (\ref{r8}) give  a simple way of computing all moments of the position space correlator which (apart from the lowest ones) are finite and scheme-independent.

 Although here we   focused on the topological  density correlator in QCD-like theories with a discrete spectrum,  the results in this work  can be easily generalized to any  2-point function in generic holographic theories: 
 \begin{itemize}
 	\item Here we focused on a dimension-four operator.  For an operator  of dimension $\Delta$, the correlator will be written as a spectral sum plus contact terms in the form of a polynomial of degree $(k^2)^p$, with $p \leq \Delta - 2$. 
 	\item  Here we considered a discrete and gapped spectrum, but  our results can be easily generalized to the case of a continuous spectrum with or without a mass gap: in this case the spectral series becomes an integral and one needs to introduce an IR cut-off for gapless theories (see appendix \ref{app:gapless}).
 \end{itemize}
 
 This work is organized as follows: In Section 2 we review some generalities about the $\theta$-term and topological density operator in holography, and more specifically in the class of  five-dimensional  holographic duals to confining theories; In Section 3 we review the holographic definition of the two-point function of the topological density operator, the associated axial glueball spectrum and the calculation of  the topological susceptibility. Section 4 constitutes the core of the paper, in which we give the explicit  construction of  the holographic two-point function in terms of a series over poles and a polynomial in $k^2$, whose coefficients  are given in terms of the background functions. In Section 5 we discuss the correlation function in position space, and we also  give the integrated (over space) time-domain correlation function at zero and finite temperature. In Section 6 we focus on  a concrete model  which we work out  numerically.  The appendix contains some technical details.

\subsection*{Note on sign  conventions}
We use flat Minkowski  metric $\eta_{\mu\nu}$ with signature $(-,+,\ldots, +)$. We  denote four-dimensional momenta squared as
\be
k^2 \equiv \eta_{\mu\nu} k^\mu k^\nu
\ee
In our conventions, all the expressions we  write  as a function of $k^2$ are formally valid in both Lorentzian and Euclidean signature, with  $k^2> 0$ corresponding either to Euclidean momenta or to Lorentzian space-like $4-$momenta, and $k^2<0$ corresponding to Lorentzian time-like $4-$momenta. The $i\epsilon$'s  in the propagators will be used when needed, i.e. close to the poles for $k^2 <0$,  but can be dropped from the general expressions when one considers real Euclidean momenta.

\section{Theta-angle and Topological  Correlator in Holographic Theories} \label{sec:free}

Before we discuss a concrete model, in this section we discuss some universal features about the holographic description of the topological density operator (\ref{2-i}), which are specific to its character as a pseudo-scalar operator whose dimension is protected by topology in perturbation theory.

We consider a situation in which the QFT is described holographically in terms of a five-dimensional bulk geometry, which captures the dynamics at  leading order in $N^2$ (where $N$ is the number of colors), \cite{ihqcd,cs1}.

\subsection{General Considerations} \label{general}
 In 5d holographic models, the dynamics associated to the operator $q(x)$ (\ref{2-i}) is described,  to lowest order in $1/N$,  by an axion field $a(x^\mu,r)$ with a  shift-symmetric two-derivative action of the general form:
\be\label{axionaction}
S_{a} = -\frac{1}{2}M_p^3 \int d^4x \, dr\, \sqrt{-g} ~Y(\f_i) g^{MN} \partial_N a \partial_M a,
\ee
where $x^M \equiv (x^\mu,r)$ are the bulk  coordinates, $r$ the holographic coordinate transverse to the boundary,  $g_{MN}$ is the bulk metric, $M_p$ the five-dimensional Planck scale and $Y(\varphi_i)$ a scalar kinetic function which generically depends on bulk fields $\varphi_i$ other than the axion. The kinetic function can be derived from first-principle in top-down models, or can be  fixed phenomenologically in bottom-up  models\footnote{In Improved Holographic QCD, the leading behavior in the IR is determined by glueball universality, \cite{ihqcd}. In more general cases, it is determined from higher forms and compactification, \cite{yuta1}.} (as we shall do in the next section).

The metric and the other fields $\varphi_i$ in (\ref{axionaction})   are determined via Einstein equations  with the axion backreaction  ignored. For simplicity, from now on we assume that the bulk fields, other than the metric and the axion, consist of a single dynamical  scalar field $\varphi$.

The axion is then considered  a probe field propagating on a fixed background\footnote{The axion back-reaction can be also taken into account, as in \cite{yuta1,yuta2}. There it was shown that the axion backreaction is always subleading near the UV or the IR.}. Here we assume that the solution enjoys  4d Poincar\'e invariance (i.e. we take  the QFT in the vacuum on Minkowski  spacetime ),
\be \label{tht}
 g_{MN} =e^{2A(r)} diag (-1,1,1,1,1)
\ee

We also assume that the metric  has an asymptotically $AdS_5$ region as $r\to 0$,  where the  field $\varphi$ asymptotes to a constant value  $\bar{\varphi}$:
\be\label{th2}
e^{A} \simeq {\ell \over r}  , \quad \varphi \to  \bar{\varphi} ,  \qquad r\to 0.
\ee
We also assume, as in all top-down examples,  that in this limit the kinetic function $Y(\varphi)$ takes a finite value  $\bar{Y} \equiv Y(\bar{\varphi})$.

Near the boundary $r=0$,  the axion field equation becomes approximately:
\be \label{th3}
\de_r  \left( r^{-3} \de_r a \right)  + r^{-3}\eta^{\mu\nu} \de_\mu \de_\nu a \simeq  0
\ee
The general solution of this equation behaves as
\be\label{th4}
a(x^\mu, r)  = \alpha(x) + O(r^2)
\ee
The function $\alpha(x)$  is identified, up to a normalization which we fix below,  with the source of the boundary operator $q(x)$.
When $\alpha(x)$  is $x$-independent, this is (up to normalization) the QFT $\theta$-angle.

We now relate the free energies in the presence of a non-trivial  $\theta$-term on the field theory side to the bulk on-shell action. This will make the holographic dictionary  precise and highlight the importance of contact terms in the two-point function.

The fact that  the operator $q(x)$ dual to the axion,   is a pseudo-scalar operator has some non-trivial implications for the sign of its Euclidean correlation function. This requires extra care in the identification of the dual axion field, as we discuss below.

In Minkowski spacetime,  the bulk action associated with the axion together with the bulk-boundary coupling, that determines the bulk-boundary correspondence for the instanton density operator, are
\be
Z_{\rm bulk}=\int ~e^{-i~S_{a}}\sp Z_{\rm boundary}=\langle e^{-i~S_{\rm boundary}}\rangle
\label{4}\ee
where $S_a$ is defined in equation (\ref{axionaction}), and\footnote{The factor $N$ is included to match the scaling of the YM action when written in terms of 't Hooft coupling,
	\be \label{N}
	S_{boundary}^{YM} = -{N \over 2 \lambda_t} \int d^4x \, Tr F^2
	\ee
	so that the total boundary action is proportional to $N$. }
\be
S_{\rm boundary}= N  \int dt d^3x ~~\alpha(x) \,\,q(x)
\label{6}\ee
where $q(x)$ is defined in equation (\ref{2-i}).

From equation (\ref{6}) we identify  $\theta \equiv N \alpha$. We have  allowed a generic $x^\mu$-dependence of the $\theta$-angle, $\a(x)$.

We now Wick-rotate to go to Euclidean space
\be
t\to it_E\sp ds^2\to ds_E^2=e^{2A}\left[dt_E^2+dr^2+dx^idx^i\right]
\label{7}\ee
\be
S_{a}= - i {M_p^3 \over 2}\int dt_E dr d^3x \sqrt{g}\;Y(\f)e^{-2A}\left[\dot a^2+a'^2+(\pa_i a)^2\right]\equiv - iS^E_{a}\sp Z^E_{\rm bulk} = \int ~e^{-S^E_a}
\label{8}\ee

On the boundary side, the fact that $q(x)$ is  a pseudoscalar implies that under the  Wick rotation in (\ref{7}), $q(t,\vec{x}) \to -i q(t_E, \vec{x})$, therefore
\be
S_{\rm boundary}\to  N \int dt_E d^3x ~~\alpha \, q(x), \quad Z_{boundary} \to   \langle e^{- i N \int \alpha(x) q(x)  }\rangle
\label{9}\ee

The free energy ${\cal F}$ is defined in Euclidean signature as
\be \label{F1}
Z_{bulk}[\alpha] = Z_{boundary}[\alpha] = e^{-{\cal F}} .
\ee
Here $Z_{bulk}[\alpha]$ corresponds to the bulk partition function calculated with fixed leading asymptotic behavior $a(r,x^\mu) \to \alpha$ as $r\to 0$.

With these formulae come the following observations:
\begin{itemize}
	
	\item As seen in (\ref{8}), the bulk action for the axion has the proper positivity properties in Euclidean space (the free energy is positive definite),
	
	
	\item From (\ref{9}) we deduce that the operator dual to the bulk axion $a$ in Euclidean space is $i N q(x)$. Therefore, because of the $i$ in the identification above, although the two-point correlator of
	$q(x)$ at non-coincident points is negative definite\footnote{This is a consequence of reflection positivity for a pseudo-scalar operator in Euclidean space.}, the two-point correlator $G_a(x)$   we  obtain from the  holographic computation using  $a$ is {\em  positive definite}, and
	\be \label{F2}
	\< q(x) q(y)\>  =  - N^{-2} G_a (x,y),
	\ee
	where the right-hand side is defined from the correlator computed on the gravity side,
	\be \label{10}
	G_a (x,y) =  {\delta^2 \over \delta \alpha(x) \delta \alpha(y)} \log Z_{bulk}
	\ee
	In the semi-classical limit, the saddle-point approximation gives
	\be \label{11}
	\log Z_{bulk} = - {\cal F}  = -S_E^{on-shell}
	\ee,
	which translates into the expressions:
	\bea
	{\cal F}[\alpha] - {\cal F}_0  = S_a^{on-shell} && =  - {1\over 2}\int d^4x d^4 y\,\, \alpha(x)  G_a (x,y) \alpha(y)  \label{freeen} \\
	=  &&  {N^2\over 2}\int d^4x d^4 y\,\, \alpha(x) \< q(x) q(y) \>  \alpha(y)
	\nonumber  \eea
	where ${\cal F}_0$ is the contribution to the free energy from the other sectors (metric and other fields), and it is  $\alpha$-independent in the probe axion limit.
	
	\item For constant $\alpha(x) = \theta/N$, equation (\ref{freeen}) defines the {\em topological susceptibility} $\chi$,
	\be \label{F3}
	{\cal F}[\theta] - {\cal F}_0 = {V\over 2} \chi \theta^2+{\cal O}(\theta^4)  , \qquad \chi =
	\int d^4x \<q(x) q(0) \>
	\ee
	where $V$ is the volume of Euclidean space\footnote{This expression is valid for small $\theta$ only, since $ {\cal F}[\theta] $ should be a periodic function of $\theta$. The periodicity can be incorporated by making ${\cal F}$ multi-branched \cite{witten}.  This is reproduced by the holographic calculation, both in the probe limit and including the axion backreaction \cite{yuta1}, but we do not need this here. }.
	We observe that this expression is $O(1)$ in the large-$N$ limit when expressed in terms of the $\theta$-angle, thus showing the consistency of our holographic identification of $N q$ as  the dual operator of the axion field $a$.
	
	\item In Yang-Mills theory one finds $\chi >0 $, which seems at odds with the fact that $\<q(x) q(0) \>  < 0 $ for all $x \neq 0$. The resolution is well-known, \cite{vicari}. There is a contact term of the form
	\be \label{F4}
	\<q(x) q(0) \>  =  C  \delta^{(4)}(x) + \ldots
	\ee
	where $C$ is a constant whose sign is not fixed by reflection positivity. In the next section, we shall show that this term, as well as other contact terms will emerge naturally from the holographic computation. In particular,  the coefficient $C$  can be computed explicitly, and it is always positive in holography\footnote{In more general cases, for operators which are not exactly marginal, the contact terms may come with a divergent coefficient and  should be subtracted by holographic renormalization. }
	
\end{itemize}

Most of the  results described up to this point are already known in the  literature, and they were presented here in preparation of  the main purpose of this work:   the holographic determination   of the full distributional form, including contact terms,  of the correlator. This  is the subject of the next section.

As the discussion needs some information about the interior (IR) of the bulk, to make the treatment concrete, we restrict to a  class of holographic models  known as Improved Holographic QCD \cite{ihqcd}, which have specific (confining) IR properties and  which we review in the next subsection.


\subsection{Topological density dynamics in holographic confining theories}
\label{review}

 We consider a   5D bulk theory  containing the metric $g_{MN}$, a dilaton field $\f$ dual to a  relevant operator in the UV and the axion field $a$ dual to the operator $q(x)$ defined in (\ref{2-i}). The action  is:
\be \label{action1}
S_{bg}  + S_a
\ee
where  $S_a$ is the axion action given in (\ref{axionaction}), and
\be \label{action}
S_{bg} = M_p^3 \int d^5 x \sqrt{-g} \left[ R  -{1\over 2} g^{MN}\de_M \f \de_N\f   - V(\f)\right]
\ee
The first term in (\ref{action1})  describes the metric and dilaton dynamics and  the second term governs the axion dynamics. Here, $M_p$ is the five-dimensional Planck scale, and $V(\f)$ and $Y(\f)$ are the dilaton  potential and axion  kinetic function, whose features will be specified below.

We assume exact shift symmetry for $a$, so that  $V$ and $Y$ depend only on $\f$ and not on $a$. This shift symmetry may (and in general, will) be broken by non-perturbative effects, but this is not important for our discussion, and we ignore this fact for simplicity.

\subsubsection{Background solution}

 We  consider  a Poincar\'e-invariant background solution ({\em vacuum}) specified by the  $g_{MN}$ and the dilaton $\f$, of the form:
\be
\label{eq:zerotsol}
ds^2= e^{2A(r)} (dr^2 -dt^2+ d\vec{x}^2),  \qquad \f = \f(r)
\ee

The bulk geometry is determined by the potential $V(\f)$. We assume it to be such that the theory has  a conformal fixed point in the UV, and that it  is gapped in the IR.

The first property is realised if $V$ has an extremum at $\f=0$, close to which
\be \label{VUV}
V(\f) \simeq - {12 \over \ell^2} + {m^2 \over 2} \f^2 + {\cal O}(\f^4), \qquad  - {4 \over \ell^2} < m^2 < 0,
\ee
The extremum  $\f=0$ corresponds to a UV fixed point, where the space-time approaches $AdS_5$ with length $\ell$.  In the semiclassical limit,   $M_p^3 \ell^3 \sim N^2 \gg 1$. The field $\f$ then corresponds to a relevant deformation by an operator of  dimension:
\be \label{Delta+}
\Delta_+ =2 +  2 \sqrt{1+ {m^2\ell^2 \over 4}} < 4,
\ee
This deformation drives the theory away from the fixed point in the IR. Close to the UV fixed point, the scale factor  and dilaton behave as
\be
r\to 0:\quad e^{A(r)} \simeq {\ell \over r}, \quad \f(r) \simeq \f_- r^{\Delta_-} \qquad \Delta_- \equiv 4- \Delta_+ >0.
\ee
where the constant  $\f_-$ corresponds on the field theory side to the source of the relevant operator.

One can also implement a marginally relevant coupling in the UV, which can be matched to QCD perturbation theory: in this case, one should consider the UV fixed point to lie at $\varphi \to -\infty$ , where \cite{ihqcd}
\be \label{log UV}
V(\varphi) \to - {12\over \ell^2} +  V_1 e^{\kappa \varphi} +\ldots
\ee
where $V_1$ is  a (negative) constant (related to the $\beta$-function coefficient) and $\kappa$  determines the dictionary between the bulk field  and boundary coupling. This case is qualitatively similar to taking $\Delta_- \ll 1$. For simplicity, in this  and the following sections, we choose  to have a relevant operator and a UV fixed point at $\varphi=0$. We use instead the phenomenologically more realistic asymptotics (\ref{log UV}) in the numerical example in section 6.

We now discuss the IR side of the background solution. We will consider theories with a mass gap since this matches the IR behavior of Yang-Mills theory in four dimensions. Also, the presence of a mass gap greatly simplifies the derivation of a spectral representation for the boundary correlator, as it guarantees  that the correlator has an analytic expansion for small momenta.

 A mass gap arises if the potential grows sufficiently fast as  $\f \to \infty$, and has no other  extremum at intermediate values of $\f$.
The many possibilities have been studied extensively in \cite{ihqcd}. There is however only one choice that satisfies the following two criteria

1. The theory is not scaling in the IR (with hyperscaling violation)

2. The asymptotic glueball trajectories have $m^2_n\sim n$ for large $n$.

This fixes  the following behavior
\be \label{potential}
V(\f) \simeq - V_{\infty}\f^{1/2}  e^{\sqrt{2\over 3} \;\f}, \qquad \f \to +\infty
\ee
where $V_\infty$ is a positive constant. This  asymptotic form  gives rise to 4d Yang-Mills-like behavior for the glueball spectra \cite{ihqcd}. The space-time extends to $r\to +\infty$, where
\be \label{IR}
r\to +\infty: \quad A(r) \simeq -\Lambda^2 r^2  \quad, \f \simeq  \sqrt{6} \Lambda^2 r^2
\ee
where $\Lambda$ is a characteristic infra-red mass scale.

With the large-$r$ asymptotics  (\ref{IR}), the  model has a gapped spectrum consisting of an  infinite  tower of  discrete energy excitations (corresponding to scalar and tensor glueballs).  Moreover, the energy levels  $m_n^2$ (corresponding to the glueball masses) obey a linear asymptotic behavior,
\be\label{linearglue}
m_n^2 \propto \Lambda^2 n \, , \qquad n \to +\infty.
\ee

\subsubsection{Axial sector}
The axial sector is encoded in the action $S_a$ in equation (\ref{axionaction})  for an axion-like field (dual to the field theory operator $q(x)$ defined in (\ref{2-i}) ) which is treated as a probe\footnote{This approximation can be lifted, and the full axion backreaction can be taken into account, as it was done in \cite{yuta1,yuta2,yuta3}. This will affect the details of the solution but it does not change the qualitative features  on which the results in the work depend.} on top of the background solution (\ref{eq:zerotsol}).

To be specific, we take   $Y(\f)$ to have the following asymptotics for small and  large $\f$ (which correspond respectively to the UV and IR of the background solution):
\be\label{c1c4}
Y(\f)  \to  \left\{ \begin{array}{ll}Y_0 & \quad \f \to 0 \; \textrm{or}\; e^\varphi \to 0 \\
Y_{\infty} e^{\sqrt{6} \f} &\quad \f \to +\infty  \end{array} \right.
\ee
where $Y_0$ and $Y_{\infty}$ are positive constants.  In holographic Yang-Mills,  the  large-$\f$ behavior above  is fixed by glueball universality, i.e.  the statement that in the asymptotic spectrum of the various glueball towers $m_n^2\sim C\, n$, the coefficient $C$ should be universal,  and in particular it  should be the same for the $0^{++}$ (scalar glueball) and $0^{-+}$  (pseudoscalar glueball) towers. This fixes the coefficient $\sqrt{6}$ in the exponent in equation  (\ref{c1c4}), \cite{ihqcd,cs1}.

It is convenient to rewrite the action (\ref{axionaction}) for the axion in the background (\ref{eq:zerotsol})  as:
\be \label{actionZ}
S = - {1\over 2\ell^3} \int d^4x \int_0^{+\infty} dr {\cal Z}(r) \left[(a')^2 + \de_\mu a \de^\mu a\right]
\ee
where we introduce the axion kinetic function
\be\label{Zdef}
{\cal Z}(r) =  (M_p \ell)^3 Y(\f(r)) e^{3A(r)}.
\ee
At the UV and IR ends of the radial direction, this function behaves as
\be\label{top3}
r\to 0:\;\; {\cal Z}(r) \simeq {\cal Z}_0 {\ell^3 \over r^3}, \qquad r \to +\infty: \;\; {\cal Z}(r) \simeq {\cal Z}_\infty e^{3 \, \Lambda^2 \, r^2},
\ee
where
\be \label{Z0}
{\cal Z}_0 \equiv (M_p \ell)^3 Y_0,
\ee
and ${\cal Z}_\infty$ is a constant, which is determined by $Y_{\infty}$ and by the scale of the solution in the IR, and whose value is not important in what follows.

The equation of motion for the bulk axion is
\be \label{axeq}
\left[\de_r {\cal Z}(r) \de_r   + {\cal Z}(r)\eta^{\mu\nu} \de_\mu \de_\nu\right] a =0
\ee
The homogeneous $x^\mu$-independent  axion solution $a(r)$ can be written explicitly,
\be \label{axsol}
a(r)  = \alpha +  \ell^3 \,  Q  \int_0^r {dr \over {\cal Z}(r) }
\ee
where $\alpha$ and $Q$ are integration constants. Close to the boundary, the solution (\ref{axsol}) behaves as
\be \label{axUV}
a(r) \simeq  \alpha  + {Q \over 4 {\cal Z}_0}  r^4  + \ldots \qquad r \to 0.
\ee
We can recognize from this expansion, that the  parameter $\alpha$ corresponds to  the source of the operator dual to $a$, and the parameter $Q$ fixes the vacuum expectation value of the same operator. Regularity in the IR then fixes $Q$ as a function of $\alpha$. Here, regularity is the requirement that
\be \label{axreg}
\lim_{r\to +\infty} a(r)  =0
\ee
This can be justified on the basis that these axion-dilaton models may be obtained from dimensional reduction of theories where the axion  arises as a form field which wraps an internal circle which shrinks to zero size in the IR. Regularity in the dimensional uplift then requires (\ref{axreg}). Imposing this condition, to a given value of the source corresponds a unique regular solution, with a vev determined by the source, \cite{yuta1}.

We can be more precise in the normalization of the axion field and its relation to the topological density $q(x)$. We have normalized the axion action (\ref{axionaction})   by $M_p^3 \sim N^2/\ell^3$, therefore the on-shell action for the axion will be naturally of order $~ N^2 \alpha^2$.  As we discussed in subsection \ref{general}, the contribution to the free energy from the topological density $q(x)$ is $O(1)$ in the large-$N$  limit,  when expressed in terms of the $\theta$-angle. This is consistent with our identification of  the operator dual to $a$ as $ N q(x) $.
We therefore make the identification (valid in Lorentzian signature\footnote{In the Euclidean signature, the identification of the vev picks up an extra $i$: 
\be
Q   = -i N  \< q \> .
\ee}):
\be \label{alphaN}
\alpha\, \, \text{mod} (2\pi/N) = {\theta \over N},  \qquad   Q   = N  \< q \> .
\ee
Here,  we took  into account the fact that $\theta$ is a periodic variable, whereas $\alpha$ takes values on the real axis. The identification of the vev then  follows from the usual holographic dictionary, if we take into account the normalization of the bulk axion kinetic term and the fact that, as we pointed out above, the dual operator to $a$ is $N q$. 



\section{The holographic two-point function}

As discussed in section \ref{general}, in order to capture the holographic two-point function {\em including} the correct  topological susceptibility it is necessary to carefully keep track of contact terms. This is automatic if one is careful to give a definition of the Fourier-transformed correlator in terms of masses and residues, in such a way that it corresponds to a well-defined distribution.

Our main goal in what follows,  is to  show how to reconstruct the full two-point correlator  from the spectrum of {\em normalizable} linear  perturbations around the vacuum.

 We shall show that  this is possible  up to a finite number of contact terms, which have to be added to the expansion in poles. They are related to  the first few terms of the zero-momentum expansion of the correlation function. Some of these contact terms come with a  divergent coefficient in the limit $r\to 0$, which require counterterms to be added to the action.

We  define the momentum space correlator by
\be \label{2pt-1}
G_a(k) = \int d^4x e^{-i k_\mu x^\mu} G_a(x).
\ee

In momentum  space, the Euclidean action (which according to the sign conventions established in section \ref{general} is the negative of (\ref{actionZ}) ) reads:
\be \label{action-k}
S_E = {1\over 2\ell^3} \int { d^4 k \over (2\pi)^4}\int_0^{+\infty} dr  {\cal Z}(r) \left[ |a_k'|^2
+ k^2 |a_k|^2  \right]  \qquad k^2 \equiv k^\mu k_\mu
\ee
where $a_k(r)$ are the bulk axion field  Fourier modes. We assume $k^2 >0$, and we shall obtain the Euclidean correlator.
The results can be extended in a standard way  to Lorentzian (timelike) momenta upon analytic continuation with an appropriate $i\epsilon$ prescription.

The holographic two-point function $G_a(k)$ of the topological density is computed  from the bulk action (\ref{action-k}),  evaluated on a solution of the bulk axion  equation of motion. In momentum space the equation of motion reads
\be \label{2pt2}
 \left({\cal Z}a_k' \right)' - k^2 {\cal Z} a_k =0
\ee
subject to the regularity condition (\ref{axreg}) in the IR, i.e.  the  solution has to vanish as $r \to \infty$ (more precisely, it has to be normalizable with respect to the measure associated to the Sturm-Liouville problem (\ref{2pt2}) ).

With these boundary conditions, after an integration  by parts and working in momentum space,  the Euclidean  action $S_a^E$, defined in equation (\ref{8}),  takes the form
\be \label{2pt3}
S_a^{on-shell} =-{1\over 2\ell^3}  \int {d^4k \over (2\pi)^4} \left[ {\cal Z}(r) a_{-k}(r)  a_{k}'(r) \right]_{r\to 0}.
\ee
This can be written in the form (\ref{freeen})  in terms of axion source $\alpha_k \equiv a_k(r=0)$  by introducing the particular solution ${\cal K}_k(r)$ of  (\ref{2pt2}) which has unit normalization in the UV and is regular as $r\to \infty$,
\be \label{2pt4}
a_k(r) = \alpha_k {\cal K}_k(r),  \qquad  \lim_{r\to 0}{\cal K}_k(r) =1  \qquad  \lim_{r\to +\infty}{\cal K}_k(r) = 0
\ee
The on-shell action is then given by
\be \label{2pt5}
S_a^{on-shell} = -{1\over 2\ell^3} \int {d^4k \over (2\pi)^4}  \alpha_k \alpha_{-k} \left[ {\cal Z}(r) {\cal K}_k'(r) \right]_{r\to 0}.
\ee
and comparing with (\ref{freeen}) we can read-off the correlator
\be \label{2pt6}
G_a(k) = \ell^{-3} \left[{\cal Z}(r) \de_r {\cal K}_k(r) \right]_{r\to 0}
\ee

\subsection{The topological susceptibility}

Before analyzing the correlator in (\ref{2pt6}) at arbitrary momentum, we  first review how to extract the topological susceptibility from equation (\ref{2pt6}) at $k=0$ \cite{data-paper}. Indeed, by combining equations (\ref{F2}) and (\ref{F3}), we obtain
\be\label{top1}
\chi = - {1\over N^2} G_a(k=0)
\ee
At zero-momentum, the bulk-to-boundary propagator ${\cal K}(r)$ coincides with the homogeneous solution  (\ref{axsol}), with the choice of a unit source $\alpha$  and  a vev parameter  $Q$, chosen in such way that ${\cal K}(r)$ vanishes as $r\to \infty$, as prescribed by equation (\ref{axreg}):
\be \label{top2}
\displaystyle{{\cal K}_{0}(r) = 1 - {{\int_0^r {dr' \over {\cal Z}(r')}  \over \int_0^{+\infty} {dr' \over {\cal Z}(r')}}}}
\ee
The function ${\cal Z}(r)$ is defined in (\ref{Zdef}) and its asymptotic behavior is given in equation (\ref{top3}).  Note that with these asymptotics,  the integrals in equation (\ref{top2})  are finite.
From (\ref{top1}) and (\ref{2pt6}) we  obtain
\be\label{top4}
\chi =  {1 \over N^2} \left(\ell^3 \int_0^\infty {dr \over {\cal Z}(r)}\right)^{-1}
\ee
By the definition (\ref{F3}),  this quantity obtains contributions from  the coefficient $C$, appearing in equation (\ref{F4}): equation (\ref{top4}) confirms that in the holographic model it is finite and positive\footnote{This result can be easily generalized to generic axions (scalars without potential) that couple to many other scalars via their kinetic terms. In this case, the function ${\cal Z}(r)$ is determined by all the scalars contributing to the background.}, as expected. We shall also find that  there are other contact terms (proportional to derivatives of the Dirac delta function) which  will turn out to be scheme-dependent. However, they  do not contribute to the topological susceptibility, which is unambiguously given by equation (\ref{top4}) and is manifestly positive.

 In a theory like Improved Holographic QCD, described in section \ref{review}, the topological susceptibility is naturally of the order $\Lambda^4$, where $\Lambda$ is the nonperturbative scale of the bulk solution, i.e. the scale  entering  in the scale factor  in the IR asymptotics (\ref{IR}). A heuristic  argument to show  this,  regardless of the details of the bulk solution, is to approximate   the function ${\cal Z}(r)$ in (\ref{Zdef}-\ref{top3}) as\footnote{It can be checked in numerical examples that this is a good approximation.}:
 \be \label{Zapp}
 {\cal Z}(r) \simeq  Z_0 {\ell^3 \over r^3} e^{3\Lambda^2 r^2}
 	\ee
 i.e. to effectively take the bulk as AdS space with a soft exponential wall in the IR
 Inserting  (\ref{Zapp}) in (\ref{top4}) we can estimate:
 \be
 \chi \simeq {Z_0\over N^2} \left( \ell^3 \int_0^{{1\over \Lambda}} dr {r^3 \over \ell^3}  \right)^{-1}  = cst \, \Lambda^4
 \ee
where  we approximated the exponential with a hard cut-off at $r\simeq \Lambda^{-1}$. The result scales like $\Lambda^4$ times a dimensionless constant, which depends on the details of the model .

\subsection{The axial glueball spectrum} \label{sec:spectrum}

The two-point function  of the topological density has poles at the  masses of bound-states, which are created from the vacuum by the operator $q(x)$. In Yang-Mills theory,  these states are the pseudoscalar $0^{-+}$  glueballs. In the holographic model we are considering, where the spectrum is gapped and discrete, these poles are isolated and countably infinite.
Close to the n-th pole, the Euclidean  two-point function behaves as
\be \label{gb1}
G_a(k)  \simeq  {f_n^2 \over k^2 + m_n^2 } \qquad k^2 \simeq -m_n^2
\ee
where $f_n$ are the axial glueball decay  constants\footnote{This terminology derives from the fact that, if we think of the modes  corresponding to the poles as weakly coupled scalars, then their kinetic  term would be  normalized by $1/f_n^2$,  the same way the pion decay constant $f_\pi$ appears in the normalization of the pion kinetic action. }. 


We will show below that the positivity of the pole residues is guaranteed by the holographic  expression for the two-point function, equation (\ref{2pt6}).  The fact that the residues are positive,  is consistent with  the fact that bulk eigenmodes   are associated to physical  propagating states on the boundary.  A negative residue would have meant the corresponding state is a ghost (for a single massive scalar this is the same as requiring  reflection positivity).


Both the masses $m_n$ and the residues $f_n$ are calculable in holography from the spectrum of normalizable  linear fluctuations  of the bulk axion field (see e.g. \cite{IKP}). In this section we review the calculation of the masses and residues.  Since the axion equation is quadratic, the linear perturbation equation is the same as the background equation, i.e. equation (\ref{2pt2}).

It is a standard procedure to translate  the field equation (\ref{2pt2}) into an analog single-particle quantum-mechanical problem.  Then,  normalizability is equivalent to square-integrability of the corresponding wave-function. Define the axion wave-function:
\be \label{gb2}
\psi(r) = {\cal Z}^{1/2}(r) a(r).
\ee
where we temporarily dropped the index $k$ from $a_k(r)$. Equation (\ref{2pt2}) can then be written as a Schr\"odinger equation,
\be\label{gb3}
-\psi'' + V \psi = E \psi
\ee
where the potential $V(r)$ and energy  $E$  are given by
\be\label{gb4}
V(r) = {1\over 2} {{\cal Z}'' \over {\cal Z}} - {1\over 4} \left( {{\cal Z}' \over {\cal Z}}\right)^2, \qquad E = -k^2
\ee
From the UV and IR behavior of ${\cal Z}$ (\ref{top3}) we can infer the  small-$r$ and large-$r$ behavior of the potential,
\be \label{gb4-i}
r\to 0: V(r) \simeq {15\over 4}{1\over r^2} \qquad r\to +\infty: V(r) \simeq 9 \Lambda^4 \, r^2
\ee
Therefore,  the Schr\"odinger operator in equation (\ref{gb3}) has a discrete spectrum  (which one can show to be positive and gapped \cite{ihqcd}) of  normalizable eigenfunctions,  corresponding  to discrete eigenvalues $E_n = m_n^2$, where normalizability is as usual,
\be \label{gb5}
\int_0^{+\infty} dr |\psi|^2 = 1.
\ee
This  condition  translates into the finiteness of the coefficient of the  four-dimensional kinetic term for the corresponding mode, which corresponds to a propagating particle of mass $m^2_n = E_n$ in four dimensions. This can be seen by dimensionally reducing the kinetic term of the bulk axion field with the ansatz:
\be \label{gb5-i}
a(r,x) = {\cal Z}^{-1/2}(r)\psi_n(r) \phi(x)
\ee
where $\psi_n(r)$ is an eigenfunction of the radial Hamiltonian corresponding to the Eigenvalue $E_n \equiv m_n^2$. Inserting equation  (\ref{gb5-i}) into the action (\ref{action-k}) gives an effective  four-dimensional Euclidean Klein-Gordon action:
\be \label{gb6}
S_n =  {1\over 2\ell^3}\int d^4x \int_0^{+\infty} dr {\cal Z} (r)\left[ ( a')^2 + (\de_\mu a)^2 \right]=    {1\over 2\ell^3}  \int d^4x \left[ (\de_\mu \phi)^2 + m_n^2  \phi^2\right]
\ee
	
In the equation above, the radial derivative term has been replaced by the eigenvalue $E=m_n^2$ by an integration by parts. Boundary terms vanish due to the normalizability of the wave-function $\psi(r)$, and we have used the normalization condition (\ref{gb5}). 

As $r\to 0 $,  the solution to equation (\ref{gb3}) has two possible asymptotic behaviors $\psi^{\pm}(r)$,
\be\label{gb7}
\psi^- (r)\sim  r^{-3/2} , \; \psi^+(r) \sim  r^{5/2} \quad \Rightarrow \quad a^-(r) \sim cnst, \; a^+(r) \sim r^4
\ee
The normalizability condition (\ref{gb5})  selects the $r^{5/2}$ behavior, which corresponds to a pure vev asymptotics $a^+(r)$  for the axion field.

As shown  in \cite{ihqcd}, with the potential asymptotics given by equation (\ref{gb4-i}), the spectral problem admits an infinite discrete set of strictly positive eigenvalues $E_n = m_n^2$. For large quantum number $n$, the spectrum behaves as:
\be \label{gb8}
m_n^2 \propto \Lambda^2 n   \qquad n \to +\infty
\ee
where $\Lambda$ is a fixed energy scale\footnote{This behavior can be understood from the fact that, for large energies, the potential is essentially that of a harmonic oscillator on the half line $[0, +\infty)$. The proportionality constant in equation (\ref{gb8}) happens to be equal to 12, as a result of the coefficient of  the quadratic potential at infinity in (\ref{gb4-i}). }.

The pole residues in (\ref{gb1}) are given by:
\be \label{gb9}
f_n^2  = \ell^{-3} \left[{\cal Z}\left| \psi_n' - {{\cal Z}' \over 2\cal Z} \psi_n \right|^2 \right]_{r=0}.
\ee
 This expression was derived heuristically  in \cite{IKP}, and in Appendix \ref{app:res} we give a simple derivation  which requires only an analysis of equation (\ref{2pt2}) near the pole $k^2 \simeq -m^2_n$.

 Expression (\ref{gb9}) makes manifest the positivity of the residues, announced at the beginning of this subsection, provided that the  function ${\cal Z}$ controlling the bulk axion kinetic term has the correct (positive) sign:   absence of ghost-like particles on the boundary is guaranteed in holography if the bulk  theory is healthy.


In the next section, we carefully compute the full correlator as a sum over poles, and as a by-product give an independent derivation of expression (\ref{gb9}).

\section{Constructing the full correlator} \label{sec:full}
As explained in the previous section, the behavior of the two-point correlator close to a pole  (i.e. the position of the pole and the residue) can be completely determined by solving the spectral problem (\ref{gb3}). Here we want to answer the question: to what extent does the spectral data completely determine the correlator, in such a way that one can  write:
\be \label{fc0}
G_a(k) =  \sum_n {f^{2}_n \over {k^2 + m_n^2}} \qquad \textrm{?}
\ee

As we argue below, equation (\ref{fc0})  is ill-defined as it stands, and the spectral data is  not enough to determine the two-point function.

Consider the correlator $G_a(k)$ at large-$k$: a standard calculation in holography (reproduced  in Appendix B) shows that the large-$k$ limit is independent of the details of the IR geometry and, in an asymptotically $AdS_5$ space-time, it is given by
\be \label{fc1}
G_a(k) \sim k^4 \log k^2 .
\ee
If $G_a(k)$ were simply given by a series of poles of the form (\ref{fc0}),  equation (\ref{fc1}) together with the linear asymptotics   (\ref{gb8})  would require  the residues $f_n$ to grow at least as fast as
\be \label{fc2}
f_n \sim n \qquad n \to \infty
\ee
Indeed, if the sum in equation (\ref{fc0}) was convergent,  the correlator at any finite and large $k$ could be approximated by the sum over the first $N$ poles with $m_n^2 \lesssim k^2$, plus a (small, approximately  $k$-independent) remainder,
\be
G_a(k) \simeq \sum_{n=0}^N {f_n^2 \over k^2}
\ee
 where $N\simeq k^2/\Lambda^2$. If the right hand side  has to scale as $k^4 \log k^2$, then the sum should behave as:
\be
 \sum_{n=0}^N f_n^2  \simeq {k^6 \over \Lambda^6} \log k^2  = N^3 \log N
 \ee
which requires at least (\ref{fc2}).

Note however, that a scaling like  (\ref{fc2})  would imply that the general term of a series like (\ref{fc0}), for any fixed $k$, grows as $n$ as $n \to \infty$. This means that such a series cannot   converge (not even in a distributional sense).

The root of the problem is that given a function that behaves at infinity as in (\ref{fc1}), one cannot write an expansion in poles as (\ref{1}). For this to be possible the function must vanish at infinity in the whole complex plane. Thus one could have anticipated that $G(k)$ does not admit such an expansion as in (\ref{fc0}).

 Indeed it is common knowledge that, in order to write the spectral representation, one must subtract the UV behavior. After this is taken care of,  the two-point function takes the form of  a sum over poles plus a polynomial in $k^2$ (see e.g. \cite{Bogolyubov:1975ps}).  A way to see this is  to write a spectral series not for  $G(k)$, but for  the function $G(k)/k^6$, which  has the required regularity at infinity.   Dividing by $k^6$,  we have not changed the locations of the poles, but we may have introduced some poles at $k^2=0$. Therefore, in general we have:
\be\label{corr5}
{G_a(k) \over k^6}  = {C_0 \over k^6} + {C_2 \over k^4} + {C_4 \over k^2}  +\sum_n {g_n^2 \over k^2 + m_n^2}.
\ee
where $C_{0,2,4}$  are some (yet undetermined) constants and $ g_n$ are new residues such that  now the sum converges for any value of $k^2$ away from the poles. It is straightforward to relate the coefficients $g_n$ in the expression to the original $f_n$ and the eigenvalues $m_n^2$:
\be\label{corr6}
g_n^2 = - {f_n^2 \over m_n^6}
\ee
With $f_n^2  \sim  n^2$ and $m_n^2\sim n$  at large $n$, we have $g_n^2 \sim 1/n$ and the series in (\ref{corr5}) converges  for any finite $k^2$.

From equation (\ref{corr5}) , we arrive at the result:
\be\label{corr7}
G_a(k) = C_0 + C_2\,k^2 + C_4 \, k^4 -  k^6 \sum_n {f_n^2 \over m_n^6(k^2 + m_n^2)}
\ee
where  $C_i$ are constants.  With the asymptotics (\ref{gb8}) and (\ref{fc2})  the series is now convergent  for any  $k^2$ away from the poles, and the expression for the correlator is well-defined.

 The  coefficients  of the monomials in $k^2$ are related to the first two derivatives of $G_a$ in $k=0$,
\be \label{corr8}
C_0 = G_a(0), \quad C_2 = {d G_a \over dk^2} \Big|_{k^2 = 0 } , \quad  C_4 = {1\over 2}\left({d\over dk^2}\right)^2 G_a \Big|_{k^2=0},
\ee
and must be obtained independently of the poles and residues. They  correspond to contact terms in position space, which have no effect at finite separation. By performing a distributional Fourier transform, we find
\be \label{corr9}
G_a(x) = C_0 \delta^{(4)}(x) - C_2 \Box  \delta^{(4)}(x) + C_4 \Box^2 \delta^{(4)}(x) + G_{nl}(x)
\ee
where the last term is a distribution with support not limited to the origin.

That the momentum space  correlator has  the form (\ref{corr7}) was first argued long ago in \cite{Seiler}. The  argument relied on distributions and was formulated  in position space. In momentum space, the form (\ref{corr7})  can be obtained directly using  the Mittag-Leffler theorem about pole expansions, which we recall in Appendix \ref{App:ML-th}. For this result to apply, it is necessary that $G_a(k)$ is analytic around $k^2=0$.  This is the case in the current situation, in which  the IR has a mass gap, i.e.  the lowest  eigenstate of the Hamiltonian problem in equation (\ref{gb3}) is   strictly positive.

Notice that only the  $C_0$ term gives a non-zero contribution  when the correlator is integrated  over space-time (equivalently, it is the only contribution  to the value at $k=0$ in Fourier space). In other words,  the non-local part of the correlator does not contribute at all to the susceptibility (\ref{F3}), nor to the higher  moments of the correlator up to order $x^4$.  In particular we have the relations:
\be \label{chi1}
\chi =\int \<q(x) q(0) \> =- {C_0 \over N^2},
\ee
\be \label{chi2}
 \chi' = \int x^2 \<q(x) q(0) \>  = 8 {C_2 \over N^2} ,
 \ee
 \be\label{chi3}
   \chi'' = \int x^4 \<q(x) q(0) \> = -192  {C_4 \over N^2}.
\ee
Thus, the coefficients $C_i$ determine  the first  moments of the correlation function.

The expression (\ref{corr7}) was obtained, based on general field theory expectations and mathematical consistency.  In the following subsections,  we provide an  explicit  holographic computation  of the correlator in  the form    (\ref{corr7}). This  includes the computation of   the coefficients $C_i$. We also  re-derive  the expression   in equation (\ref{gb9}) for the residues  in terms of bulk wave-functions.


\subsection{The contact terms}

We have  established that the general series expansion in poles of the two-point function has the form (\ref{corr7}).  In this and the following section, we show how to compute the coefficients $C_i$ and $f_n$ holographically. In this section, we start with  the coefficients of the contact terms.

By looking at  equation (\ref{corr7}) as a power series in $k^2$, we  notice that the spectral data $m_n^2$ and $f_n^2$ only enter the two-point function starting at order $k^6$. Therefore, we can determine the coefficients $C_i$ by the lowest three orders in  $k^2$, in  the small-$k$ expansion of the bulk-to-boundary correlator, ${\cal K}_k(r)$,  defined in (\ref{2pt4}). We then use the definition (\ref{2pt6})  to compute the two-point function  $G_a(k)$ up to order $k^4$.

The bulk-to-boundary correlator ${\cal K}_k(r)$ satisfies  the radial equation (\ref{2pt2}), that we reproduce here for convenience,
\be \label{ct8}
\left({\cal  Z}  {\cal K}_k' \right)' = k^2  {\cal Z} {\cal K}_k.
\ee
We treat the right hand side   as a small perturbation   for small $k^2$, and  setup a perturbation expansion by defining:
\be \label{ct10}
{\cal K}_k(r) = {\cal K}_0(r) + k^2 {\cal K}_2(r) + k^4 {\cal K}_4(r) + O(k^6)
\ee
The fact that the theory has a mass gap, ensures that the expansion is analytic in $k^2$. We then solve equation (\ref{ct8})  order by order for the functions ${\cal K}_{2n}(r)$. At each order we impose the unit-source boundary conditions in the UV and normalizability condition in the IR:
\be \label{ct9}
 {\cal K}_k(r) \to 1 \quad r\to 0, \qquad {\cal K}_k(r) \to 0 \quad r\to +\infty
\ee

The general solution of equation (\ref{ct8}) at order $(k^2)^{n}$ can be found recursively:
\be\label{ct12-0}
{\cal K}_0(r)  = c_{0} \int_0^r  {du  \over {\cal Z}(u)} + d_{0},
\ee
\be\label{ct12}
{\cal K}_{2n}(r)  = \int_0^r {du  \over {\cal Z}(u)} \int_{+\infty}^u du' {\cal Z}(u') {\cal K}_{2n-2}(u') + c_{2n} \int_0^r  {du  \over {\cal Z}(u)} + d_{2n}  \quad  n\geq 1
\ee
The integration constants $c_{2n}$ and $d_{2n}$ are determined at each order $n$ by imposing the boundary conditions (\ref{ct9}), which translate into:
\be \label{ct-bc}
 UV: \; {\cal K}_{0}(0)=1, \quad   {\cal K}_{2n}(0)=0 , \; n> 0,  \qquad IR:\;  {\cal K}_{2n}(+\infty)=0.
 \ee

 We have written equation (\ref{ct12-0}) and (\ref{ct12}) in such a way that all the terms except the last one vanish in the UV as $r\to 0$. Then, the UV boundary condition implies:
\be \label{ct13}
d_0 = 1, \qquad d_{2n} = 0 \;\; n \geq 1.
\ee
The IR boundary condition ${\cal K}_{2n}(+\infty) = 0$ then gives:
\be\label{ct14-0}
c_0  = -  \left(\int_0^{+\infty}  {du  \over {\cal Z}(u)} \right)^{-1},
\ee
\be\label{ct14}
c_{2n} = c_0 \int_0^{+\infty} {du  \over {\cal Z}(u)} \int_{+\infty}^u du' {\cal Z}(u') {\cal K}_{2n-2}(u'),  \quad  n\geq 1 .
\ee
Notice that the integrals in (\ref{ct12}) and \eqref{ct14} are formally infinite and require a regulator at $+\infty$. However, the regulator can be safely removed leaving a finite limit for $\mathcal{K}_{2n}$: using (\ref{ct13}-\ref{ct14})  in (\ref{ct12-0}-\ref{ct12}), one can equivalently write
\be \label{ct14-1}
{\cal K}_{0} (r) = 1 + c_0 \int_{0}^r {du \over {\cal Z}(u)} ,
\ee
\be \label{ct14-2}
{\cal K}_{2n}(r) = c_0 \int_0^r  {du \over {\cal Z}(u)}\int_0^{+\infty} {du' \over  {\cal Z}(u')} \int_{u}^{u'} du''  {\cal Z}(u'') {\cal K}_{2n-2}(u'') ,
\ee
where $c_0$ is given in (\ref{ct14-0}). We have written equations (\ref{ct14-1}-\ref{ct14-2}) in such a way that the boundary conditions at $r=0$ in (\ref{ct-bc}) are manifestly satisfied and all the integrals are finite.

The expression (\ref{ct14-1}) can be equivalently written as:
\be    \label{kappa0}
{\cal K}_0(r) =  -c_0  \int_r^{+\infty}  {du  \over {\cal Z}(u)}
\ee
Using the recursion formula (\ref{ct14-2})  it is not hard to obtain the  explicit expressions for ${\cal K}_2(r) $ and ${\cal K}_4(r)$:
\be \label{kappa2}
{\cal K}_2(r) = -c_0^2 \int_0^{r}  {du_1  \over {\cal Z}(u_1)}\int_0^{+\infty}  {du_2  \over {\cal Z}(u_2)} \int_{u_1}^{u_2} du'     {\cal Z}(u') \int_{u'}^{+\infty}  {du'' \over {\cal Z}(u'')}
\ee
\be \label{kappa4}
\!\!\!\!\!\!\!\!\!\!{\cal K}_4(r) = -c_0^3 \int_0^{r}  {du_1  \over {\cal Z}(u_1)}\int_0^{+\infty}  {du_2  \over {\cal Z}(u_2)} \int_{u_1}^{u_2} du'     {\cal Z}(u') \int_0^{u'}  {du'' \over {\cal Z}(u'')}\int_0^{+\infty}  {du''' \over {\cal Z}(u''')}  \int_{u''}^{u'''} du^{iv}     {\cal Z}(u^{iv}) \int_{u^{iv}}^{+\infty}  {du^v \over {\cal Z}(u^v)}
\ee

We can finally obtain the two-point function order by order in $k^2$,   to match equation  (\ref{corr7}):
\be \label{ct15}
G_a(k) = \sum_{n=0}^{\infty} C_{2n}(k^2)^{n}.
\ee
Inserting equation (\ref{ct14-2}) in the general expression (\ref{2pt6}) gives explicit expressions for the coefficients $C_{2n}$:
\be \label{ct16}
C_0 =  \ell^{-3} c_0, \qquad
C_{2n} =\ell^{-3}c_0 \left[ \int^{+\infty}_0 { du \over {\cal Z}(u)} \int^{u}_0 du' {\cal Z}(u') {\cal K}_{2n-2}(u')\right]\quad n\geq 1
\ee
In particular, the first three terms in the expansion (\ref{ct15}) give the coefficients of the  contact terms $C_0$, $C_2$, $C_4$. After a tedious calculation one finds the explicit expressions:
\be \label{C0}
C_0 = - {\ell^{-3} \over \int_0^{+\infty}  {dr  \over {\cal Z}(r)} }
\ee
\be\label{C2}
C_2 = {\ell^{-3}  \over \left( \int_0^{+\infty}  {dr  \over {\cal Z}(r)} \right)^2 } \int_0^{+\infty}{du \over {\cal Z}(u)} \int_u^{0} du'\, {\cal Z}(u') \int_{u'}^{+\infty} {du'' \over {\cal Z}(u'') }
\ee
\bea
C_4= && {\ell^{-3}  \over \left( \int_0^{+\infty}  {dr  \over {\cal Z}(r)} \right)^3 }\left[\int_0^{+\infty}  {dr  \over {\cal Z}(r)} \int_0^{+\infty}{du \over {\cal Z}(u)} \int_u^{0} du'\, {\cal Z}(u') \int^{u'}_{0} {du'' \over {\cal Z}(u'') } \int^{u''}_{+\infty} du'''\, {\cal Z}(u''')   \int^{+\infty}_{u'''} {du^{iv} \over {\cal Z}(u^{iv}) }  \right.\nonumber \\
- && \left. 
  \Bigg(\int_0^{+\infty}{du \over {\cal Z}(u)} \int_u^{0} du'\, {\cal Z}(u') \int^{u'}_{0} {du'' \over {\cal Z}(u'') } \Bigg) \Bigg(\int_0^{+\infty}{d\tilde{u} \over {\cal Z}(\tilde{u})} \int^{\tilde{u}}_{+\infty} d\tilde{u}'\, {\cal Z}(\tilde{u}') \int_{\tilde{u}'}^{+\infty} {d\tilde{u''} \over {\cal Z}(\tilde{u}'')} \Bigg) \right] \label{C4}
\eea
The lowest order result  (\ref{C0}) coincides with   the result of section 3.1 for the topological susceptibility.

Beside the contact terms, the formula (\ref{ct16}) can be used  to obtain all the  coefficients  of the series in  $k^2$, equation (\ref{ct15}),  purely in terms of background functions. We explicitly  write  the $k^6$ coefficient  as an example:
\bea
C_6 =  &&  -{\ell^{-3}  \over \left( \int_0^{+\infty}  {dr  \over {\cal Z}(r)} \right)^4 }
\left[ \left(\int_0^{+\infty}  {dr_1  \over {\cal Z}(r_1)}\int_0^{+\infty}  {dr_2  \over {\cal Z}(r_2)}\right) \times \right. \nonumber \\
&& \left. \!\!\!\!\!\!\int_0^{+\infty} {dr_3 \over {\cal Z}(r_3)} \int_0^{r_3}  du   {\cal Z}(u) \int_0^{u} {d u'\over {\cal Z}(u')} \int_{u'}^{+\infty}  du''   {\cal Z}(u'')\int_{0}^{u''} {d u'''\over {\cal Z}(u''')} \int_{u'''}^{+\infty}  du^{iv}  {\cal Z}(u^{iv}) \int_{u^{iv}}^{+\infty} {d u^v\over {\cal Z}(u^v)} \right. \nonumber \\
- && \left.  \quad \left(\int_0^{+\infty}  {dr_2  \over {\cal Z}(r_2)}\right) \left( \int_0^{+\infty} {dr_3 \over {\cal Z}(r_3)}  \int_0^{r_3}  du   {\cal Z}(u)\int_0^{u} {d u'\over {\cal Z}(u')} \right) \times \right. \nonumber \\  && \nonumber \\
&& \left. \left( \int_0^{+\infty}  {dr_1  \over {\cal Z}(r_1) } \int_{r_1}^{+\infty}  du   {\cal Z}(u) \int_0^{u}  {d u'  \over {\cal Z}(u') }    \int_{u'}^{+\infty}  du''   {\cal Z}(u'')    \int_{u''}^{+\infty}  {du'''  \over {\cal Z}(u''') }   \right) \right. \nonumber \\
- && \left.    \quad  \left(\int_0^{+\infty}  {dr_2  \over {\cal Z}(r_2)}\right) \left( \int_0^{+\infty} {dr_3 \over {\cal Z}(r_3)}  \int_{r_3}^{+\infty}  du   {\cal Z}(u)\int_{u}^{+\infty} {d u'\over {\cal Z}(u')} \right) \times \right. \nonumber \\  && \nonumber \\
&& \left. \left( \int_0^{+\infty}  {dr_1  \over {\cal Z}(r_1) } \int_0^{r_1}  du   {\cal Z}(u) \int_0^{u}  {d u'  \over {\cal Z}(u') }    \int_{u'}^{+\infty}  du''   {\cal Z}(u'')    \int^{u''}_{0}  {du'''  \over {\cal Z}(u''') }   \right) \right. \nonumber \\
+&& \left.  \quad \left( \int_0^{+\infty} {dr_1 \over {\cal Z}(r_1)}  \int_0^{r_1}  du   {\cal Z}(u)\int_0^{u} {d u'\over {\cal Z}(u')} \right)  \left( \int_0^{+\infty} {dr_2 \over {\cal Z}(r_2)}  \int_{r_2}^{+\infty}  du''   {\cal Z}(u'')\int_0^{u''} {d u'''\over {\cal Z}(u''')} \right) \times \right. \nonumber \\
&& \left. \left( \int_0^{+\infty} {dr_3 \over {\cal Z}(r_3)}  \int_{r_3}^{+\infty}  du^{iv}   {\cal Z}(u^{iv})\int_{u^{iv}}^{+\infty} {d u^v\over {\cal Z}(u^v)} \right) \label{C6}
\right]
\eea
Notice that, like the integrals in \eqref{ct12} and \eqref{ct14} above, \eqref{C4} and \eqref{C6} are also require a regulator at $+\infty$ in intermediate steps,  however the full result is finite in the IR. There may be UV divergences from the integration extremum at zero, which will be discussed in the following subsection. 

The coefficients of the $k^2$ expansion beyond $k^4$  can be matched with the expansion in $k^2$  of the series over poles, i.e. the last term in (\ref{corr7}),  which starts at  $O(k^6)$:
\be \label{sumrule1}
\sum_{n = 0}^{+\infty} {k^6 \over m_n^6} {f_n^2 \over k^2 +m_n^2} = \sum_{n = 0}^{+\infty} \sum_{k=0}^{+\infty} k^{6+2k}(-1)^k  {f_n^2 \over m_n^{8+2k}}
\ee
Matching the coefficients $C_{2n}$ of (\ref{ct15}) with the above expression  results in an infinite set of sum rules  in terms of the masses $m_n$ and residues $f_n$, of the form:
\be \label{sumrule2}
C_{2p} =  (-1)^p\sum_n {f_n^2 \over m_n^{2p+2} }\qquad p \geq 3
\ee
As the coefficients  $C_{2p}$ are completely determined  by the background  solution ${\cal Z} (u)$ by the recursion formulae (\ref{ct16}),   the sum rules (\ref{sumrule2})  relate in a nontrivial way the masses and residues to the background solution.  The lowest such sum rule is found for $p=3$ and reads:
\be \label{sr6-i}
C_6  = - \sum_{n=0}^{+\infty} {f_n^2 \over m_n^{8} }
\ee
where $C_6$ is given in (\ref{C6}).

\subsection{UV Divergences} \label{sec:UV}

The results we have obtained for the contact terms in the previous subsections, would be the end of the story, if all the integrals in equations (\ref{C0}-\ref{C4}) were finite. It is straightforward  to observe that this is the case for  all integrals reaching infinity. This is due to the exponential behavior of ${\cal Z}$ as $r\to \infty$, and to the fact that whenever the integrals in \eqref{C0}, \eqref{C2} have $+\infty$ as one of its extrema, ${\cal Z}$ appears in the denominator. For \eqref{C4} and \eqref{C6}, see the remark after \eqref{C6}.

The same, however, does not hold  at the $r=0$ end of the integral: there we find divergences.  This can be seen  by regulating the boundary at a finite but small radial coordinate $r = \epsilon$, and substituting $\epsilon$ in the bounds of integration whenever there is a zero. By inspecting the (cut-off regulated) expressions (\ref{C0}-\ref{C4}), and recalling that for small $r$,
${\cal Z}(r)  \sim 1/ r^3$,
we come to the following conclusions:
\begin{enumerate}
\item $C_0$ is finite. This is also well-known from the QFT side, \cite{vicari}.
\item $C_2$ has a  $1/\epsilon^2$ divergence  from  the middle integral in equation (\ref{C2}).
\item $C_4$ has a $\log \epsilon$ divergence, from the integral in $du'$ in the first line of equation (\ref{C4}) (the second line on the other hand is finite as $\epsilon \to 0$).
\item All other coefficients $C_{2p}$ with $p\geq3$   are finite. This can be  checked  for example for  $C_6$ using the explicit expression (\ref{C6}). Notice that some of the  individual  terms still need to be regulated by cutting-off the integrals at $r=\epsilon$, but the full expression has a finite limit as $\epsilon \to 0$.
\end{enumerate}
The fact that the contact terms are divergent is not surprising, as this corresponds to quadratic and logarithmic local UV divergences in the field theory, which are well-known to arise as near-boundary divergences in holography.  In fact,  the cut-off regulated on-shell action for an arbitrary boundary  source $\alpha(x)$ has, to quadratic order in $\alpha(x)$, the Euclidean momentum-space expression
\be \label{UV1}
S_a[\alpha]^{(\epsilon)}  = -{1\over 2} \int {{d^4 k}  \over (2\pi)^4} \alpha_k \alpha_{-k} G_a(k)=
\ee
\be
=  -{1\over 2}   \int {d^4 k  \over (2\pi)^4} \left[ C_0 \alpha_k \alpha_{-k} + C_2^{(\epsilon)} k^2 \alpha_k \alpha_{-k}  + C_4^{(\epsilon)} k^4 \alpha_k \alpha_{-k}\right] + \text{non-local},
\ee
where
\be \label{UV2}
C_2^{(\epsilon)} \sim {1\over \epsilon^2}, \qquad C_4^{(\epsilon)} \sim \log \epsilon \qquad \epsilon \to 0,
\ee
while $C_0$ and the non-local part (which comes from the pole expansion in (\ref{corr7})) have  a finite limit as $\epsilon \to 0$.  As expected,  the divergent terms are purely local, and correspond to quadratic and logarithmic divergences of 2- and 4-derivative terms in coordinate space. 


The lowest order term in derivatives is finite, and this is a consequence of the fact that the  bulk axion field  is massless: the   would-be divergent non-derivative boundary  term for an operator of generic dimension $\Delta$ and mass $m^2 \ell^2= \Delta(\Delta-4)$ is
\be \label{UV2-ii}
{(4-\Delta) M_p^3\over 2 \ell} \int_{r=\epsilon}  d^4x\, \sqrt{\gamma}\, \phi^2
\ee
where $\phi$ is the corresponding bulk field and $\gamma$ is the induced boundary metric. The prefactor in (\ref{UV2-ii})  vanishes for $\Delta  = 4$ (equivalent to bulk  massless fields).

The fact that the zero-mode term  is finite corresponds to the fact that the presence of a constant $\theta$-angle does not introduce extra UV divergences on the field theory side, and this is nicely reproduced in holography:
 This is not the case once the $\theta$-term becomes space-time dependent, since in this case the $\theta(x) F \tilde{F}$ is no longer topological. Therefore terms involving derivatives are still divergent.

The fact that the divergences appear in local terms allows us to renormalize them by local boundary counterterms, with the usual procedure of holographic renormalization. The correct counterterms have been written down for a general Einstein-axion-dilaton system by Papadimitriou \cite{papa} and we refer the reader to that work for their expressions.  Demanding that the divergences are cancelled  however does not fix the result completely and introduces a scheme-dependence in  $C_2$ and $C_4$, since after subtracting the divergence, there is a freedom which manifests in local, covariant {\em finite} counterterms:
\be \label{UV3}
S_{ct}^{(2)} = C_2^{ct} \int_{r=\epsilon} d^4 x \sqrt{\gamma} \f^{2/\Delta_-} \gamma^{\mu\nu} \de_\mu a \de_\nu a , \quad S_{ct}^{(4)} = C_4^{ct} \int_{r=\epsilon} d^4 x \sqrt{\gamma}  \Box a \Box a
\ee
As a consequence, the first and  second moment of the topological density two-point function are scheme-dependent, and  equations   (\ref{chi2},\ref{chi3})  should be replaced by:
\be \label{UV4}
\chi' = 8{C_2^{(ren)} \over N^2} , \qquad \chi'' = -192{C_4^{(ren)} \over N^2}
\ee
where the renormalized $C_i$ coefficient depend on the choice of the finite counterterms.


\subsection{The spectral series}

Terms beyond $k^4$ in the momentum expansion make up the non-local part of the two-point function (\ref{corr7}) and are tied to the spectral data (masses and  decay constants)  of the pseudoscalar bound states, which can be obtained from the  radial Schr\"odinger problem (\ref{gb3}). In this section,  we show how to compute them holographically. We do that along the lines of the derivation in \cite{IKP}, but here we are careful to separate the contact terms and make the result rigorous (i.e. we avoid dealing with divergent series).

We consider explicitly the case of  spacelike/Euclidean momenta, $k^2 >0$.   The  usual $i \epsilon $ prescription will give the result for  generic momenta.

First, we define the Schr\"odinger version  of the bulk-to-boundary correlator,
\be \label{ct1}
\Psi_k(r) = {\cal Z}^{1/2} (r) {\cal K}_k (r)
\ee
This function satisfies
\be\label{ct2}
- \Psi''_k + V \Psi_k = -k^2 \Psi_k
\ee
where $V(r)$ is given in equation (\ref{gb4}), with UV boundary condition
\be\label{ct3}
\Psi_k \to  {\cal Z}_0^{1/2} \left ({\ell\over r}\right)^{3/2} \qquad r \to 0 ,
\ee
which follows from (\ref{2pt4}) and (\ref{top3}),   and $L^2$-normalizability in the IR.

In order to obtain the residues, one would like to relate $\Psi_k(r)$ to the eigenfunctions $\psi_n(r)$ corresponding to the energy eigenvalues $m_n^2$. However, $\Psi_k(r)$ does not admit a series expansion in the  $\psi_n(r)$, since it is not part of the Hilbert space (it is not normalizable in the UV). In  order to find such a series expansion, we have to separate the leading behavior as $r\to 0$. The non-normalizable part of the wavefunction $\Psi_k$ can be identified by solving equation (\ref{gb3}) in the UV, where the potential is approximated by
\be \label{ct4}
V(r) \simeq {15 \over 4} {1\over r^2}
\ee
and the solution has the form:
\be \label{ct5}
\Psi_k \simeq  r^{1/2} \left[ b_1(k) I_2(kr) + b_2(k)  K_2(kr) \right]
\ee
where $I_2$ and $K_2$ are modified Bessel functions and $b_1(k)$ and $b_2(k)$   are constants which are eventually fixed by the boundary condition in the UV and normalization condition in the IR. In the $r\to 0$ limit,
\be \label{ct6}
I_2(kr)  \propto k^2 r^2  + O(r^4)
\ee
therefore the first term in (\ref{ct5}) behaves as $~r^{5/2}$ for small $r$ and is UV-normalizable (cf. equation (\ref{gb7})). Hence, the non-normalizable part of the wavefunction is entirely contained in the second term  in (\ref{ct5}). 
Expanding the Bessel function for small argument, and imposing (\ref{ct3}) then fixes the coefficient  of the non-normalizable term:
\be \label{ct7}
r^{1/2} K_2(kr) \simeq {2\over r^{3/2}  k^2 } b_2(k) \quad \Rightarrow  b_2(k) = \sqrt{{\cal Z}_0} \ell^{3/2} {k^2 \over 2}.
\ee
where ${\cal Z}_0$ was defined in (\ref{Z0}).

Expanding equation (\ref{ct5}) for small $r$ leads to:
\be\label{res1}
\Psi_k(r) \simeq \sqrt{{\cal Z}_0} \left({\ell\over r} \right)^{3/2} \left[ 1  - k^2 {r^2\over 4} -  k^4{ r^4 \log r\over 16} \right] + O\left(r^{5/2}\right)
\ee
The crucial observation is now  that the non-normalizable terms (i.e. the terms proportional to $r^{-3/2}$, $r^{1/2}$ and $r^{5/2} \log r$) are independent of $b_1(k)$  (which is fixed by the IR normalization condition) and that they are completely determined  by the first few terms in the  {\em small-$k$} behavior of the wavefunction, i.e. the terms of order $k^0$, $k^2$ and $k^4$. Higher powers of $k$  enter only in the normalizable part. Therefore, we can write a small-$k$ expansion of $\Psi_k(r)$ over the  {\em whole} range  of $r$ as follows:
\be \label{res2}
\Psi_k(r) = \Xi_0 (r) + k^2 \Xi_2(r) + k^4 \Xi_4(r) + \psi_k(r)
\ee
where the first three terms capture the non-normalizable part, and $\psi_k(r)$ is part of the Hilbert space of normalizable wave-functions.

We have already determined the functions $ \Xi_i (r)$ in the previous section: according to equation  (\ref{ct1}),  up to a factor of  ${\cal Z}^{1/2}(r)$, they are the lowest three terms in the momentum expansion of the bulk-to-boundary correlator:
\be \label{res3}
\Xi_{2n} = {\cal Z}^{1/2}(r){\cal K}_{2n}(r), \qquad n=0,1,2.
\ee

We  now determine the normalizable part of equation (\ref{res2}) in terms of the eigenstate of the radial Hamiltonian. The key point is that, by construction, each term in the right hand side of equation (\ref{res2}), solves the Schr\"odinger  problem order by order in $k^2$,
\be \label{res4}
- \Xi_0'' + V \Xi_0 = 0, \qquad - \Xi_{2n}'' + V \Xi_{2n} = - \Xi_{2n-2} \quad n = 1,2.
\ee
 Inserting (\ref{res2}) into the Eigenvalue equation (\ref{ct2})  with $E = -k^2$ then gives the following equation for the normalizable wavefunction $\psi_k(r)$ :
\be\label{res5}
- \psi_k'' + V\psi_k  - E \psi_k  = - k^6 \Xi_{4}, \qquad E \equiv -k^2.
\ee
This equation can be solved using the  bulk Green's function  ${\cal G}_E(r,r')$ which inverts the operator on the left hand side: this is the solution of
\be \label{res6}
\left[- \de_r^2  + V(r) - E \right]  {\cal G}_E(r,r') = \delta(r,r'),
\ee
with normalizable boundary conditions in the UV and the IR. The (unique) normalizable solution to equation (\ref{res5}) is then given by:
\be \label{res7}
\psi_k(r) = - k^6 \int_0^{+\infty} dr'  {\cal G}_E(r,r') \Xi_{4}(r')
\ee
We can give a spectral representation to the Green's function. In the case of a Hamiltonian with a  purely discrete spectrum, this reads:
\be \label{res8}
 {\cal G}_E(r,r') = -\sum_n {\psi_n(r)\psi_n(r') \over E - E_n }
\ee
where $E_n$ are the eigenvalues of the Hamiltonian and $\psi_n$ are the corresponding  unit-normalized eigenfunctions. 

Substituting (\ref{res8}) into (\ref{res7}) and replacing   $E = -k^2$ and $E_n = m_n^2$   we obtain the  expansion:
\be \label{res9}
\psi_k(r) = -k^6 \sum_n {\psi_n(r)  \over k^2  + m_n^2 } \int_0^{+\infty} dr' \psi_n(r') \Xi_4(r').
\ee
We observe that this has the form of a sum over poles, and will ultimately give rise to the non-local part of the two-point function.

Equation (\ref{res9}) can be further simplified by noting that the integral on the right-hand side reduces to a boundary term:
\be\label{res10}
\int_0^{+\infty} dr' \psi_n(r') \Xi_4(r') = {1\over m^6_n} \left[\psi'_n \Xi_0 - \psi_n\Xi_0'\right]_{r=0}
\ee
This result is obtained by multiple integration by parts and repeated use of the Schr\"odinger equations for $\psi_n$ and equations (\ref{res4}), as shown in Appendix \ref{app:integral}.

We can now write the explicit expression  of the bulk-to-boundary propagator from (\ref{ct1}) and (\ref{res2})  as a sum of contact terms plus an expansion in  poles:
\be \label{res11}
{\cal K}_k(r) = {\cal K}_0(r) +  {\cal K}_2(r) k^2 + {\cal K}_4(r) k^4  - \sum_n {k^6\over m_n^6}{ {\cal Z}^{-1/2}(r) \psi_n(r)  \over k^2 + m_n^2 } \left[\psi'_n {\cal Z}^{1/2} - {1\over 2} \psi_n {\cal Z}' {\cal Z}^{-1/2}\right]_{r=0},
\ee
where  the contact terms arise from the first three terms in (\ref{res2}), and  we have substituted in (\ref{res10})  the explicit expression of $\Xi_0$ from (\ref{res3}). The coefficient functions of the contact terms  in (\ref{res11}) are given explicitly in equation  (\ref{kappa0}-\ref{kappa4}).  

Finally, the boundary two-point function is obtained inserting (\ref{res11}) in equation (\ref{2pt6}), which gives our final expression for the propagator :
\be \label{res12}
G_a(k) = C_0 + C_2k^2 + C_4 k^4 -  \ell^{-3} \sum_n {k^6\over m_n^6}{ \left[ {\cal Z} \left(\psi'_n - {1\over 2} \psi_n {{\cal Z}'\over {\cal Z}}\right)^2 \right]_{r=0}  \over k^2 + m_n^2 }
\ee
where the coefficients $C_{0,2,4}$ are the same as those discussed in the previous  two sections and given by equations (\ref{C0}-\ref{C4}) (plus possibly some finite counterterms).
The factor  $\ell^{-3} $ in the spectral sum eventually cancels out against the bulk metric determinant contained in ${\cal Z}$, see equation (\ref{top3}).

We have finally arrived at a fully explicit holographic expression for the correlator (\ref{res12}). A few important comments are in order:
\begin{itemize}
	\item
	  The expression (\ref{res12}) matches the general expectation (\ref{corr7}), with  the pole  residues given by\footnote{This expression had already been obtained in \cite{IKP} by essentially the same method, except that the authors had kept only the zeroth order  contact term in equation (\ref{res2}). Therefore, strictly speaking their pole series  still diverges, although the final result is formally correct.}
\be \label{res13}
f_n = \ell^{-3/2} \left[{\cal Z}^{1/2} \left|\psi'_n - {1\over 2} \psi_n {{\cal Z}'\over {\cal Z}}\right| \right]_{r=0}
\ee
Notice that the expression above is free of UV divergences  as $r\to 0$:  as $\psi_n \sim r^{5/2}$ and $Z \sim r^{-3}$ , we find that the expression contained in the square brackets in equation (\ref{res13}) has a finite value in $r=0$.
\item
The behavior at large $n$ of equation (\ref{res13}) can be estimated using the WKB approximation (see Appendix \ref{app:WKB}). This depends only on the large-$r$ and small-$r$ asymptotics of the function ${\cal Z}(r)$.   With the asymptotic behavior   (\ref{top3}), one finds that indeed
\be \label{res14}
m_n^2  \sim  \Lambda^2 n \qquad  f_n \sim \Lambda^3 n \qquad n\to \infty
\ee
in agreement with   our general expectation at the beginning of  Section  \ref{sec:full}.

We can verify  now  that the correlator (\ref{res12}) has the expected  behavior (\ref{fc1})  for large $k$.

For any finite $k$, we can approximately split the series in two parts,
\be \label{corr6-i}
k^6 \sum_{n=0}^{+\infty} {f_n^2 \over m_n^6 (k^2 + m_n^2)} \approx  k^4 \sum_{n=0}^N {f_n^2 \over m_n^6}   +  k^6 \sum_{n=N}^{+\infty} {f_n^2 \over m_n^8}
\ee
where $N$ is such that $ m_N^2 \simeq k^2$. In writing (\ref{corr6-i}), for   $n < N$, we have neglected  $m_n^2$ in the denominator, and for $n > N$ we have neglected $k^2$.
We can estimate the splitting point $N$ by (\ref{res14}):
\be \label{corr6-iii}
N \approx {k^2 \over \Lambda^2}.
\ee

 We now  separately discuss  the two terms in (\ref{corr6-i}).

First, consider   the second term in (\ref{corr6-i}):  by (\ref{res14}), the general term  behaves as   $f_n^2/m_n^8\sim \Lambda^{-2}n^{-2}$. The sum is  therefore the remainder of a convergent series, i.e. we can write
\be
k^6 \sum_{n=N}^{+\infty}{f_n^2 \over m_n^8} \sim {k^6 \over \Lambda^2} \sum_{n=N}^{+\infty} {1\over n^2} \sim {k^6 \over  \Lambda^2 N} \sim k^4 \qquad N\to +\infty
\ee
where we have used the fact that the remainder of the series of $1/n^2$ scales like $1/N$  and in   the last step we have replaced $N$ by (\ref{corr6-iii}).
Therefore,  the second  term in equation (\ref{corr6-i})  is $O(k^4)$ at large $k$.

Consider now the first term in (\ref{corr6-i}). By (\ref{res14}),  the argument of the sum scales as $f_n^2/ m_n^6 \approx 1/n $. For large $N$,  the sum   behaves   as:
\be
k^4 \sum_{n=0}^N {f_n^2 \over m_n^6} \sim k^4 \sum_{n=n_0}^N {1\over n} \sim k^4 \log N \sim  k^4 \log k^2/\Lambda^2 \qquad N\to +\infty
\ee
where in the second step we have denoted by $n_0$ a reference point where the asymptotic behavior (\ref{res14}) sets in and we used the fact that the partial sum  of $1/n$ up to $N$ diverges logarithmically with $N$.

 Based on the discussion above,  the first term in (\ref{corr6-i})   dominates over the second one, and all in all, we obtain that  for large $k$:
\be \label{corr6-ii}
G_a(k) \sim   - k^4 \log k^2/\Lambda^2 +O(k^4)
\ee
i.e.  the expected large-$k$ behavior (\ref{fc1}).

\item Equation (\ref{res12}) gives the Euclidean  boundary correlator as   a series over free-field correlators. Therefore,  the continuation to Minkowski  is straightforward: it is  unchanged   for space-like momenta ($k^2>0$).  For timelike momenta ($k^2<0$), one should  follow the usual $i\epsilon$ prescriptions, e.g. replace $k^2 + m^2_n \to  k^2 + m^2_n - i \epsilon$ for the Feynman propagator, $k_0 \to k_0  + i \epsilon$  for retarded, etc.

Note that the  calculation presented here, gives an alternative to the usual holographic prescription for the retarded correlator, \cite{Son,Skenderis}  where one  imposes infalling conditions for wavefunctions.

\item  The derivation we have given proves an assumption we have used in the previous two sections, i.e. that the correlator has an analytic expansion in $k^2$, around zero, provided the spectrum of the radial Hamiltonian is gapped\footnote{Note that in this section we did {\em not} make this assumption on the normalizable part of the wavefunction  in (\ref{res2}), which we assumed completely generic}. This result hinges on the expression (\ref{res8}) for the bulk Green's function with non-vanishing $E_n$. If the lowest eigenvalue were zero  (or if the Hamiltonian had a continuous spectrum starting at zero energy) this would produce an extra non-analytic  term of order lower than $k^6$ in the small-momentum expansion (for example, in an $AdS_5$  background we would find a $k^4 \log k^2$ term, as can be verified by explicit calculation using Bessel functions). We show an expression adapted for gapless theories in Appendix \ref{app:gapless}

\item
A final remark about sum rules.  If  one takes  the ``naive'' expression (\ref{1}) at face value,
one would be tempted to write sum-rules that relate the lowest moments of the correlator to a sum over poles, and to write expressions like:
\be \label{nosum}
\int d^4 x \< q(x)q(0) \>^{naive} = \sum_n {r_n \over m_n^2}
\ee
This however is incorrect since the sum (as noted earlier) is divergent.
Instead,     expressing the momentum space correlator as in (\ref{res12}) makes the first four moments completely independent of the pole expansion: for example evaluating (\ref{res12}) at  $k^2 = 0$  one  obtains\footnote{Recall the change of sign in going from $G_a(k)$ to $\< q(k)q(-k) \>$}
\be \label{nosum2}
\< q(0)q(0) \>  = -  \frac{C_0}{N^2} 
\ee
 while the series over poles drops out. Therefore for this particular correlator one cannot obtain the susceptibilities (\ref{chi1}-\ref{chi3}) in terms of sum rules. This is good news, since the expression (\ref{nosum}), with $r_n = - f_n^2 / N^2$  would lead to a wrong (negative) sign of the topological susceptibility, whereas \eqref{nosum2} has the correct sign, cf. equation (\ref{C0}).

On the other hand, expression (\ref{res12}) does give an infinite set of sum rules for higher moments, obtained by expanding the denominator in the pole sum around $k^2=0$. In momentum space they can be written by taking  derivatives of the correlator (\ref{ct15}) at $k^2=0$,

\be
\left[ \left({d \over d k^2}\right)^p \<q(k) q(-k)\>\right]_{k^2=0} =  - \, {p! \over N^2} C_{2p}  
\ee

 In position space  they take  the general form:
\be \label{res15-i}
\int d^4x (x^2)^p \< q(x)q(0) \> = (-1)^{p+1}{\Gamma_p \over N^2} C_{2p} 
\ee
where $\Gamma_p$ is a combinatorial factor, given by:
\be
\Gamma_p = 2^{2p} (p+1)! p!
\ee
For $p\geq 3$ the moments can either be computed in terms of the background using the recursion formula (\ref{ct16}), or in terms of the spectral data by using the relations  (\ref{sumrule2}). The first nontrivial example occurs  for $p=3$:
\be \label{res15-ii}
\int d^4x (x^2)^3 \< q(x)q(0) \> =  + {9216 \over N^2} C_6 = - {9216 \over N^2} \sum_{n = 0}^{+\infty} { f_n^2  \over m_n^{8}}
\ee
 where $C_6$ is given in (\ref{C6}).

\end{itemize}

\section{Configuration space}

In the previous section, we have established an expression for the two-point function of the topological density in momentum space. Here, we want to perform the Fourier transform back to position space, since it is  in this setting that a comparison with configuration space techniques (like the lattice) is possible.

One of the well-known subtleties  of dealing with the two-point function in position space is that it behaves as
\be \label{conf1}
\< q(x) q(0) \>\sim - {1 \over |x|^8}
\ee
for $|x|$ small\footnote{i.e. small compared to the characteristic IR scale}  but finite. If we take it at face value, expression (\ref{conf1}) is not integrable near the origin and therefore it gives rise to an infinite topological susceptibility (which moreover has the wrong sign).  The resolution is that the correct way of treating the short-distance behavior is by defining $\< q(x) q(0) \>$ as an appropriate distribution, including possible $\delta$-like terms, which would regulate the behavior at the origin and give a finite integral over space-time\footnote{Recall that in order to define a distribution, a function must be locally integrable.  (\ref{conf1}) is not.}

The key point is that equation (\ref{corr7}) admits a well-defined and unambiguous Fourier transform in the distributional sense\footnote{Indeed, equation (\ref{corr7}) is a locally-integrable function of $k$ which grows polynomially at infinity and as such 1) it defines a unique distribution in momentum space and 2) it admits a well-defined distributional Fourier transform, \cite{ReedSimon}}, and therefore it leads directly to a specific distribution in configuration space.
Upon distributional Fourier transform,  the contact terms give rise to delta-functions and their derivatives (see equation (\ref{corr9})), whereas minus the last term  in (\ref{corr7}) results in
\be\label{x2}
\sum_{n=1}^{\infty}{f_n^2\over m_n^6}\int{d^4k\over (2\pi)^4}k^6{
e^{ikx}\over k^2+m_n^2} = - \Box^3 \, {1\over 4\pi^2 |x|}\sum_{n=1}^{\infty}{f_n^2\over m_n^5}K_1(m_n|x|)\;,
\ee
where we used the identities:
\be\label{x3}
\int_0^{\pi}d\theta \sin^2\theta ~e^{ia \cos\theta}={\pi J_1(|a|)\over |a|}\sp
 \int_0^{\infty}{x^2 dx\over x^2+a^2}J_1(|b| x)=|a|K_1(|a||b|)
\ee

To estimate the behavior at a distance $|x|\ll 1/m_0$, we use the expansion of $K_1$ at small argument, $K_1(z)\sim 1/z$,  for the first $N$ modes with $|x| m_N < 1$. Because  $m_N^2 \approx \Lambda^2 N$, we can  estimate:
\be
N\approx {1\over \Lambda^2 |x|^2},
\ee

 The rest of the modes will give an exponentially small tail, as $K_1(m|x|)\sim e^{-m|x|}$ at large $m|x|$,  and we can neglect them:
\be\label{x4}
\<q(x) q(0)\> \simeq - \frac{1}{N^2} \left( \Box^3 \, {1\over 4\pi^2 |x|^2} \sum_{n=0}^{N} {f_n^2 \over m_n^6}\right) \sp  \qquad |x|\;\; \ll\;\; {1\over m_0}
\ee
where the sum is cut-off at  the value $N$ such that $m_N |x| \simeq 1$.

If we  also use $f_n^2\sim n^2$ and $m_n \sim \sqrt{n}$ at large $n$, the general term behaves  as $1/n$, and therefore the sum behaves as  $\log \, N \propto \log |x|$. From (\ref{x4}) we obtain, for small but finite $|x|$,
\be \label{x4-ii}
\<q(x) q(0)\> \propto \Box^3  \left({1\over |x|^2} \log |x|^2 \right) \sim -{1\over |x|^8}
\ee
as expected\footnote{Note that the logarithm disappears since,   in $d=4$, $\Box |x|^{-2} = 0$ away from the origin. Note also that we obtained the   result (\ref{x4-ii})   at {\em finite} $|x|$, so at this level it would be wrong to include  extra terms proportional to the $\Box^2 \delta^{(4)}(x)$ which one could have thought to arise  by applying $\Box$ to $1/|x|^2$ in a distributional sense.}.

In order to clarify how equation (\ref{x4-ii}) generalizes to a singular distribution at the origin, note  that (unlike $1/|x|^8$) the {\em function}  $|x|^{-2} \log |x| $ is integrable around the origin, and therefore it defines a {\em regular} distribution, by
\be \label{x4-iii}
\left({ \log |x| \over |x|^2 }\right)[\phi] \equiv \int_{{\mathbf R}^4} d^4x {\log |x| \over |x|^2} \phi(x)
\ee
which is finite for any test function  $\phi(x)$. Then, $ \Box^3 (|x|^{-2} \log |x|)$ is unambiguously defined as the distributional derivative of the distribution defined  by (\ref{x4-iii}). It integrates to zero\footnote{One may define the integral of a distribution   by   applying  it to the constant function $f(x) = 1$, whenever this gives a finite result. This is equivalent to evaluating the distributional Fourier transform at the origin of momentum space, whenever said Fourier transform is also a function.}, consistent with the fact that its distributional Fourier transform, i.e. the last term in (\ref{corr7}), vanishes at $k=0$. The same is true for its moments up to order four.

To summarize, one may say that the definitions above give a way of handling the short-distance singularity of the correlator, which make explicit all the delta-functions  that contribute to the moments of the two-point function up to and including  fifth order. These are  the ones which cannot be obtained by a sum over poles.

We can also consider the (Euclidean) space-integrated correlator,  defined as:
\be\label{x5}
G(\tau) \equiv - N^2 \int d^3 x \, \< q(\vec{x}, \tau) q(\vec{0},0) \>,
\ee
which is a quantity that is often evaluated on the lattice.   We can obtain its expression  from the Fourier space correlator equation (\ref{corr7}) evaluated at zero spatial momentum and finite $\omega$:
\be \label{x6}
G(\omega) = C_0 + C_2 \omega^2 + C_4 \omega^4 - \omega^6 \sum_n {f_n^2 \over m_n^6(\omega^2 + m_n^2)} .
\ee
One can obtain an explicit expression for (\ref{x5}) by taking the Fourier transform term by term. The result depends on whether we are at zero or finite temperature:
\begin{itemize}
\item {\bf Zero temperature.}\\
In this case we have
\be\label{x7}
G(\tau) = \int_{-\infty}^{+\infty} {d\omega \over 2\pi}\, e^{-i\omega \tau} G(\omega).
\ee
Using the relations:
\be\label{x8}
\int_{-\infty}^{+\infty} {d\omega \over 2\pi}\, e^{-i\omega \tau} \omega^{2n} = (-)^n {d^{2n}\over d\tau^{2n}}\delta(\tau), \qquad  \int_{-\infty}^{+\infty} {d\omega \over 2\pi}\, {e^{-i\omega \tau} \over \omega^2 + m^2} = {e^{-m|\tau|} \over 2m}
\ee
we find:
\be\label{x9}
G_{T=0}(\tau) = C_0 \delta(\tau) - C_2\delta^{''}(\tau) + C_4\delta^{''''}(\tau) + {d^6\over d\tau^6} \sum_n {f_n^2\over 2 m_n^7} e^{-m_n |\tau|}.
\ee

\item {\bf Finite temperature (confined phase)}\\
In this case, to go from (\ref{x6}) to (\ref{x5})  we have to evaluate $G(\omega)$ at the Matsubara frequencies  and compute a Fourier series rather than a Fourier integral:
\be\label{x10}
G_\beta(\tau) = {1\over \beta}\sum_{k=-\infty}^{+\infty} e^{-i \omega_k \tau } G(\omega_k) , \qquad \omega_k = 2\pi k / \beta.
\ee
The result will be automatically periodic under $\tau \to \tau + \beta$. The Fourier sum can be performed term by term using the result:
\be\label{x11}
 {1\over \beta}\sum_{k=-\infty}^{+\infty} {e^{-i \omega_k \tau }\over \omega_k^2 + m^2} = {\cosh[m(\tau -\beta/2)]  \over 2 m \sinh(m\beta/2)} \qquad \tau \in [0,\beta]
\ee
and similarly for $\tau \in [n\beta,(n+1)\beta]$ with the substitution $\tau \to \tau - n\beta$.

Using equation (\ref{x11})  in (\ref{x6}) we find:
\be\label{x12}
G_\beta(\tau) = C_0 \delta_\beta(\tau) - C_2\delta^{''}_\beta(\tau) + C_4\delta^{''''}_\beta(\tau) + {d^6\over d\tau^6} \sum_n {f_n^2\over  m_n^7} {\cosh[m_n(\tau -\beta/2)]  \over 2\sinh(m_n\beta/2)}, \quad \tau \in [0,\beta],
\ee
where $\delta_\beta(\tau)$ is the periodic Dirac distribution.

In the zero-temperature limit, for $\tau>0$  we obtain
\be
{\cosh[m(\tau -\beta/2)]  \over m\sinh(m\beta/2)} \to {e^{-m\tau} \over m}, \qquad  \beta \to \infty
\ee
and similarly for $\tau <0 $ (with $\tau \to -\tau$). Therefore, (\ref{x12}) correctly reduces to (\ref{x9}) in the limit $\beta \to \infty$.
\end{itemize}

\section{A Concrete Example}

We now consider a specific  holographic model, where we compute numerically the momentum space correlator in two ways:
\begin{enumerate}
	\item Using the standard holographic prescription, i.e. computing the bulk-to-boundary correlator by solving numerically  (\ref{2pt2}-\ref{2pt4}) and evaluating (\ref{2pt6}) ;
	\item Computing the contact terms (\ref{C0}, \ref{C2}, \ref{C4}) and the  spectrum of the radial Hamiltonian (\ref{gb3})   and using the spectral sum 	(\ref{res12})
\end{enumerate}

To be specific, we now consider   the Improved Holographic Yang-Mills 5d model \cite{ihqcd,data-paper}, i.e. the sum of actions (\ref{action}) and (\ref{axionaction})   with the potential  $V$ and function $Z$ given by:
\be
V(\lambda)  = - {12\over \ell^2} \left\{ 1+ \lambda + V_1 \lambda^{4/3} \left[ \log\left(1 + V_2 \lambda^{4/3} + V_3 \lambda^2\right) \right]^{1/2} \right\},
\ee
\be
Y(\lambda) = Y_0 \left[1 + c_a \lambda^4\right],
\ee
where the bulk field $\lambda(x^\mu, r)$ is related to the dilaton by:
\be
\lambda  =  \exp \sqrt{3\over 8} \f \,.
\ee
The   parameters $V_1, V_2, V_3$ in $V$ ,  $Y_0,c_a$ in  $Y$ and the relation between the bulk field $\lambda$ and the Yang-Mills 't Hooft coupling $\lambda_t$  are fixed by comparing with lattice data and perturbative QCD, as  described in detail in \cite{data-paper}, to which we refer the interested reader. Here we limit ourselves to noting that the model admits an asymptotically AdS boundary with scale $\ell$  as $\f \to -\infty$, and that  the IR geometry is determined by the large $\varphi$ behavior which obeys the asymptotics (\ref{potential}) and (\ref{c1c4}).

We have   computed numerically  the metric and dilaton background solution (\ref{eq:zerotsol})  obeying the appropriate IR asymptotics (\ref{IR});  On this background, we consider  the momentum-space axion bulk  equations  (\ref{2pt2}) to compute the boundary correlator $G_a(k)$ using independently  the two methods described at the beginning of this section. The numerical results are displayed in the figures below.

All dimensionful quantities are expressed in units of the lightest glueball mass $m_0$, i.e.\ the square root of the lowest eigenvalue of
\eqref{gb3}, and $N_{\max}$ denotes the number of states retained in the
spectral sums. The expected value of $m_0$ is $m_0 \approx 2.6 GeV$ \cite{Athenodorou:2020ani}. The constant $\mathcal{Z}_0$ defined in \eqref{Z0} is equal to $1$ and the $M_p \ell$ product is set to $1$ for the numerics. In IHQCD, $M_p \ell$ is set by the thermodynamics to $(M_p \ell)^3 = N^2/(45\pi^2)$ \cite{data-paper}.

In the first method, we solve \eqref{2pt2} with the boundary conditions \eqref{2pt4} and evaluate \eqref{2pt6} at a small cutoff. We then subtract the coefficients $C_0, C_2, C_4$ computed from equations \eqref{ct14-2} and \eqref{ct16} with the same cutoff. The values of the coefficients $C_0, C_2, C_4$ were compared to the small $k$ expansion of $G_{a}$, and to the expressions from integrals \eqref{C0}-\eqref{C4}. They are found to agree with each other, with a relative error of at most $10^{-6}$.

In the second method, the masses are obtained from \eqref{gb3}--\eqref{gb4} and the residues from \eqref{res13}, for a number of eigenfunctions $N_{eig} = 200$. When $N_{max}>N_{eig}$, the masses and residues are then fitted to their asymptotically linear behavior over the last $20$ eigenvalues, and extrapolated until $N_{max}$.

\begin{figure}[!ht]
\centering
\includegraphics[width=0.8\textwidth]{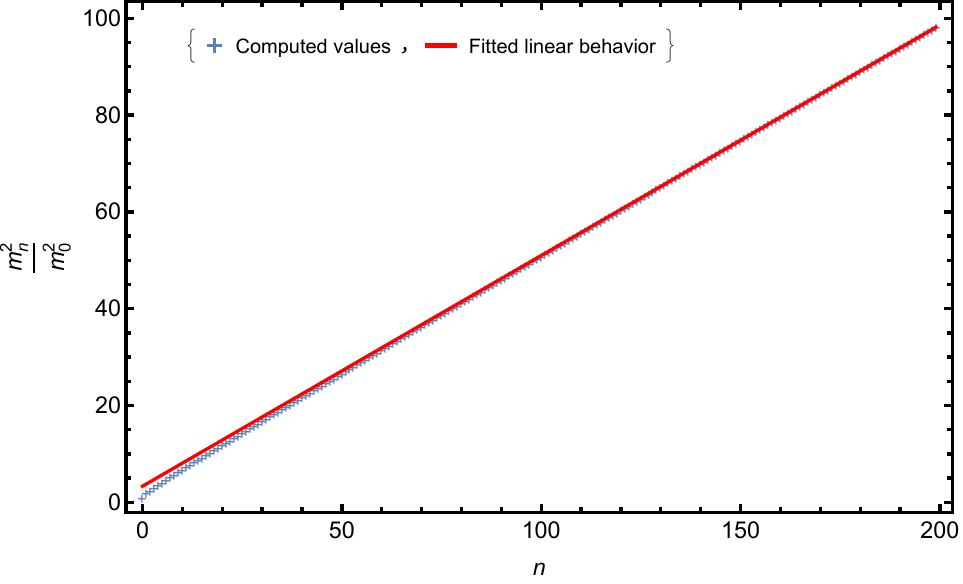}
\caption{Squared masses $m_n^2$ as function of $n$.}
\label{fig:mn2}
\end{figure}

\begin{figure}[!ht]
\centering
\includegraphics[width=0.8\textwidth]{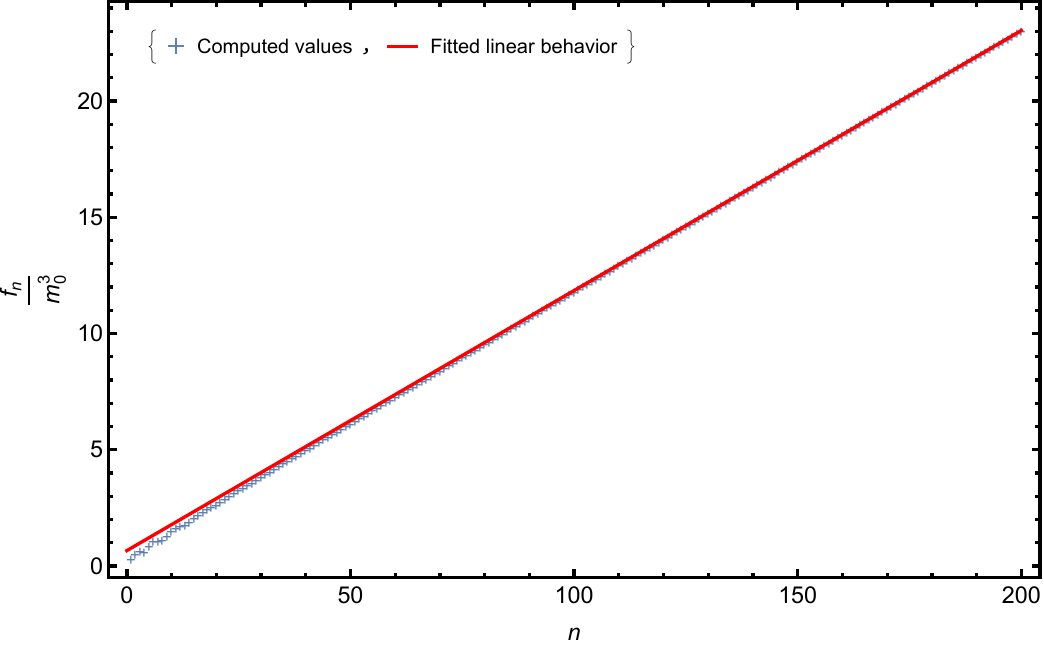}
\caption{$f_n$ as function of $n$.}
\label{fig:fn}
\end{figure}

The masses $m_n^2$ and residues $f_n$ are shown as function of $n$ in figures~\ref{fig:mn2} and \ref{fig:fn}.

\begin{figure}[!ht]
\centering
\begin{tikzpicture}[x=0.01\textwidth, y=0.01\textwidth]

  \node[anchor=south west, inner sep=0pt] (main) at (0,0)
    {\includegraphics[width=\textwidth]{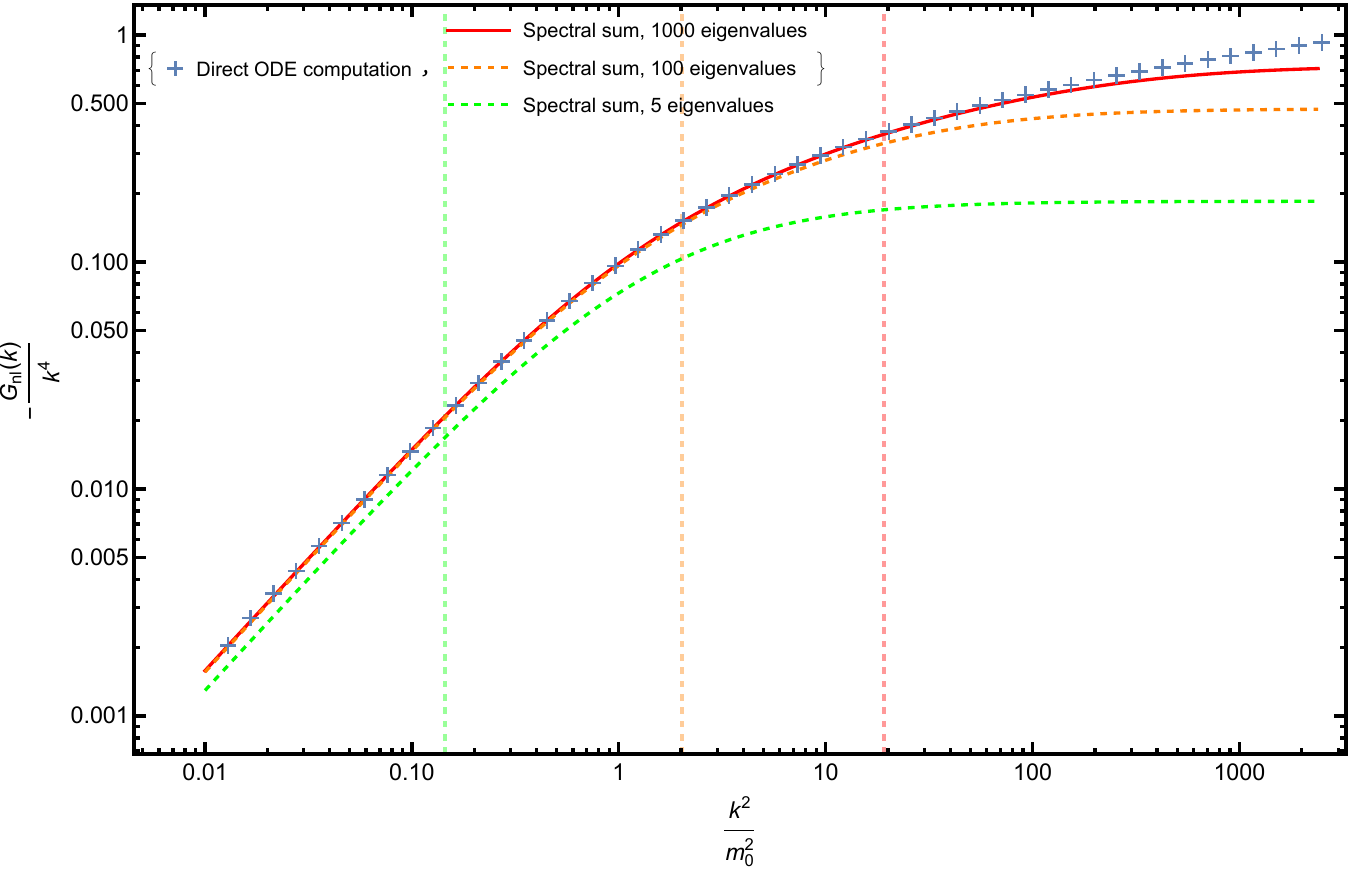}};
  \coordinate (zSW) at (14,12);   
  \coordinate (zNE) at (24,20.5);   
  \draw[black, line width=0.6pt] (zSW) rectangle (zNE);

  \node[anchor=south west, inner sep=0pt, outer sep=0pt,
        fill=white, draw=black, line width=0.6pt] (inset) at (45,12)
    {\includegraphics[width=0.3\textwidth]{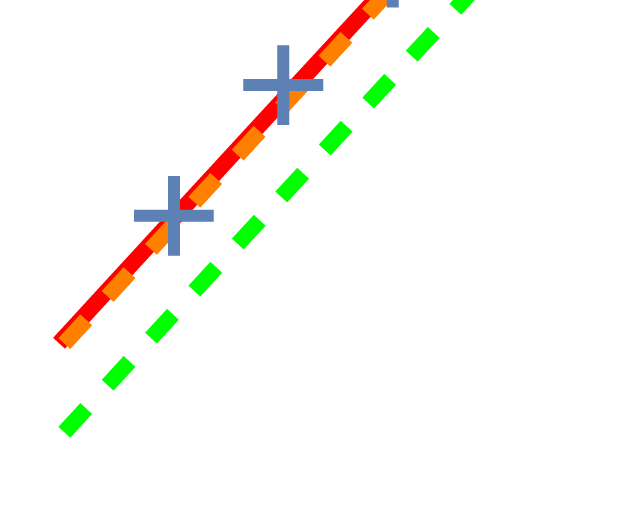}};

  \draw[dashed, black, line width=0.5pt] (zNE)          -- (inset.north west);
  \draw[dashed, black, line width=0.5pt] (zSW -| zNE)   -- (inset.south west);
\end{tikzpicture}
\caption{Non-local part of the momentum-space correlator,
$-G_{nl}(k)/k^4$, as a function of $k^2/m_0^2$. Blue crosses are obtained by
Method 1 and the other curves are obtained from Method 2 using the spectral
sum \eqref{res12} truncated at $N_{\max}=5,100,1000$ eigenvalues. Vertical
lines indicate an (arbitrary) threshold at $k\approx m_{N_{max}} /5$ under
which each sum can be trusted. The inset zooms on the small-$k$ region
marked by the rectangle.}
\label{fig:Gk}
\end{figure}

Figure~\ref{fig:Gk} compares the two methods described above for the
non-local part of the momentum-space correlator,
\be
G_{nl}(k)\equiv G_a(k)-C_0-C_2k^2-C_4k^4 =  -  \ell^{-3} \sum_n {k^6\over m_n^6}{ \left[ {\cal Z} \left(\psi'_n - {1\over 2} \psi_n {{\cal Z}'\over {\cal Z}}\right)^2 \right]_{r=0}  \over k^2 + m_n^2 }, \label{def:gln}
\ee
i.e.\ the pole series in \eqref{res12}.

In the following, we compare the results of the numerical methods 1 and 2 with analytical UV and IR estimates of the correlator. In order to write the UV expansions, we shall use the large $k$ expansion \eqref{A6beh} in appendix \ref{app:largeK}.
\be
G_a(k)\sim -a\,k^4\log k^2+\dots,\qquad a\equiv \frac{Z_0}{8}.
\label{num:a}
\ee
From \eqref{num:a} and an estimate of the correlator truncated at $N_{max}$ eigenvalues, $G_{nl}(k, N_{\max})$,
\be
\frac{G_{nl}(k)-G_{nl}(k, N_{\max})}{k^4}\sim
-a\,\log\Big(1+\frac{k^2}{m_{N_{\max}}^2}\Big),
\label{num:tailk}
\ee
where $m_{N_{\max}} \approx \sqrt{12} \Lambda \sqrt{N_{max}}$ is the mass of the last included state. The coefficient $a$ therefore controls the large $k$ and small distance correlators.

At small momentum, $G_{nl}/k^4$ vanishes linearly in $k^2$, with slope
$-\sum_n f_n^2/m_n^8$ (see equation \eqref{def:gln}). The $N_{\max}=5$ curve is offset because the truncated sum misses the tail $\sum_{n>N_{\max}} f_n^2/m_n^8\sim 1/N_{\max}$ of the slope of $G_{nl}/k^4$, which produces a vertical shift in log scale. For $N_{\max}\geq 100$ this error is already negligible and the spectral sum agrees with Method 1.

At large momentum, by equation (\ref{num:tailk})  the $G_{nl}/k^4$ scales logarithmically as $-a\log(k^2/m_0^2)$. The direct computation follows this logarithmic behavior while the spectral sum computation asymptotes to a constant at large $k$.

\begin{figure}[!ht]
\centering
\includegraphics[width=1\textwidth]{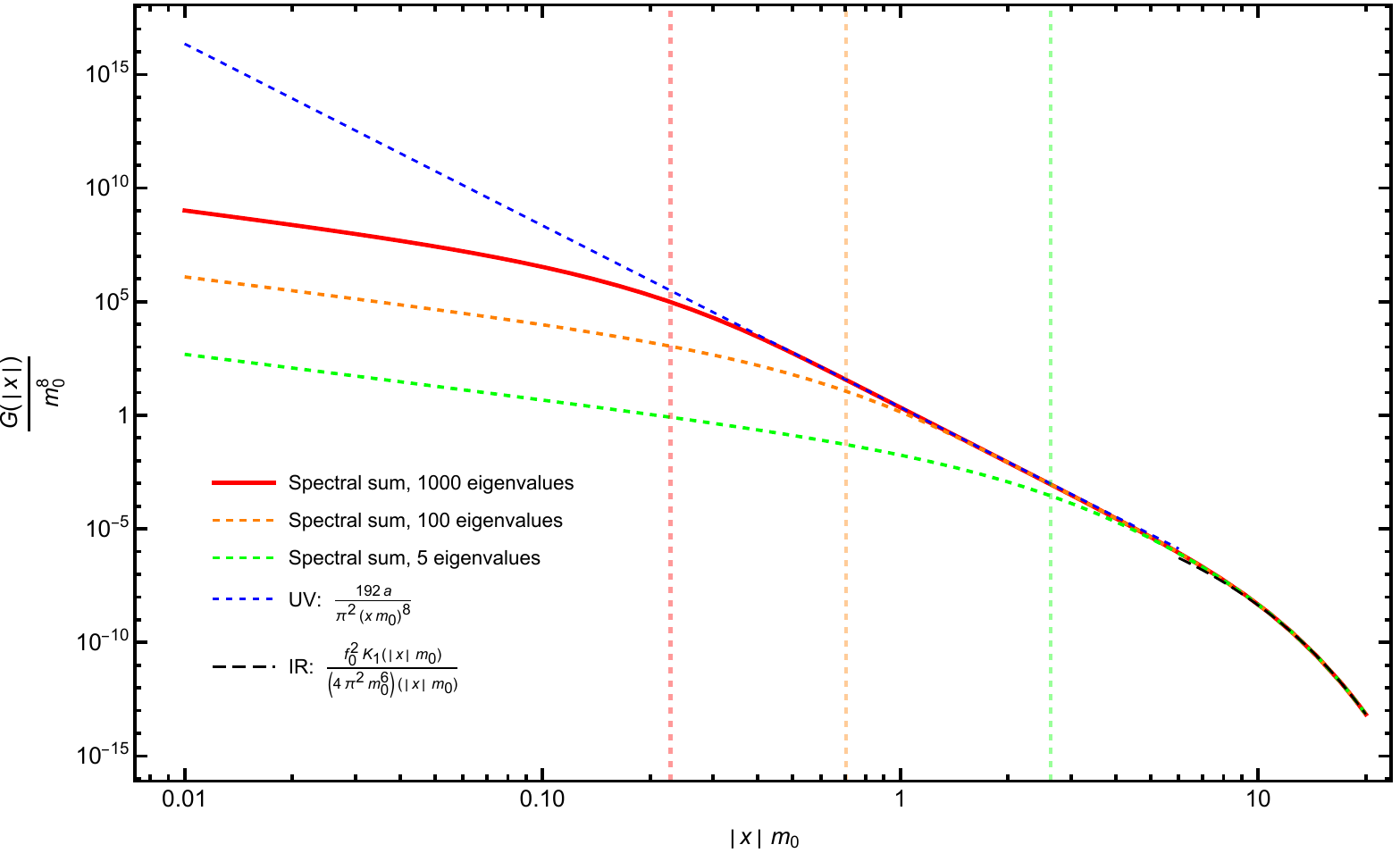}
\caption{Correlator $G(x)/m_0^8$ at $x\neq0$, computed from \eqref{num:Gx} with $N_{\max}=5,100,1000$, together with its short-distance (UV) and long-distance (IR) asymptotes.  Vertical lines indicate the limit where each sum can be trusted at $x \approx 5 / m_{N_{max}}$}
\label{fig:Gx}
\end{figure}

In figure~\ref{fig:Gx} we show the correlator as function of $x$. Away from the origin, $\Box$ can be replaced by $m_n^2$ in \eqref{x2}, so that $G_{nl}(x)$ becomes a sum of free massive propagators,
\be
G_{nl}(x, N_{max})= \sum_{n} f_n^2\,\frac{m_n K_1(m_n|x|)}{4\pi^2|x|},\qquad x\neq0 ,
\label{num:Gx}
\ee
which is shown in solid red line in figure \ref{fig:Gx} for $N_{max} =1000$ eigenvalues, and in dashed lines in orange and green for $100$ and $5$ eigenvalues respectively.

For $|x|\gg1/m_0$, the correlator is dominated by the
lightest glueball,
\be
G_{nl}(x) \approx f_0^2m_0K_1(m_0|x|)/(4\pi^2|x|),
\ee
which is shown as IR approximation in black dashed line.

For $|x|\ll1/m_0$, the correlator is
\be
G_{nl}(x) \sim 192\,a/(\pi^2|x|^8),\label{num:UVGx}
\ee
which is shown as a dashed blue line on the figure, labelled as UV approximation. Equation \eqref{num:UVGx} follows from the Fourier transform of \eqref{num:a}, using \eqref{a25}--\eqref{a26}.

Consistently with the momentum space correlator, the truncation of the spectral sum only affects very short distances. Each term in \eqref{num:Gx} behaves as $|x|^{-2}$ for $m_n|x|\ll1$, so a truncated sum interpolates between the $|x|^{-8}$ behavior and $|x|^{-2}$. The crossover occurs around $|x|\approx 5/m_{N_{\max}}$ (where the factor $5$ is arbitrary), indicated as vertical dashed lines of each color in the figure. This crossover must be taken to be sufficiently smaller than the lattice spacing for comparison with lattice data, requiring a sufficiently large $N_{max}$.

\begin{figure}[!ht]
\centering
\includegraphics[width=1\textwidth]{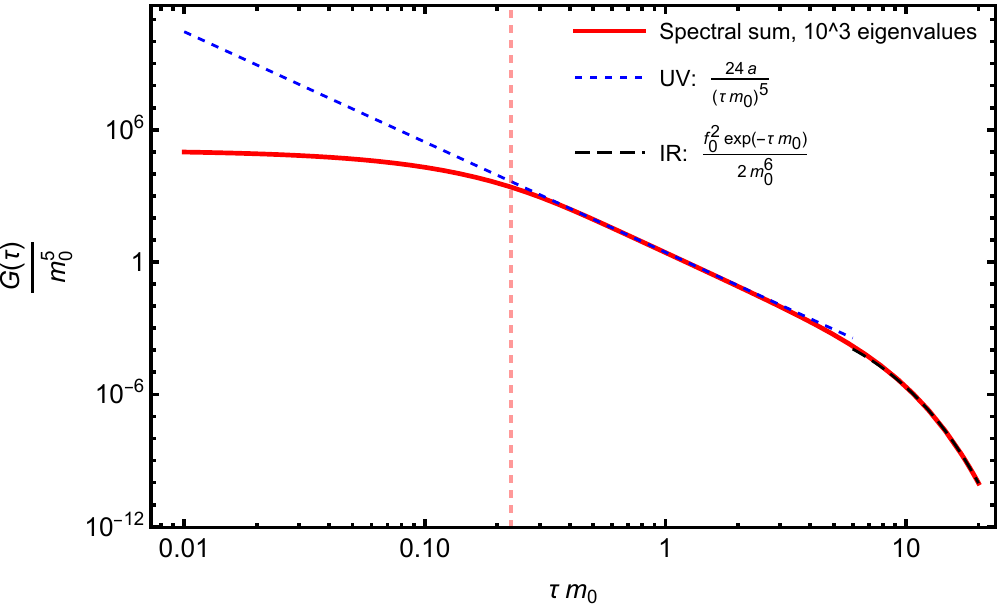}
\caption{Correlator $G(\tau)/m_0^5$ integrated over space at zero temperature,
computed from \eqref{x9} with $N_{\max}=10^3$, UV asymptote $24a/(\tau m_0)^5$ and IR asymptote $f_0^2e^{-m_0\tau}/(2m_0^6)$. The vertical line indicates the limit where each sum can be trusted at $\tau \approx 5 / m_{N_{max}}$}
\label{fig:Gtau}
\end{figure}

The space-integrated correlator \eqref{x5} at zero temperature is shown in figure \ref{fig:Gtau}. For $\tau\neq0$, \eqref{x9} reduces to
\be
G(\tau)=\sum_n \frac{f_n^2e^{-m_n|\tau|}}{2m_n}.
\ee
Its UV behavior, $24a/|\tau|^5$, follows by integrating the UV asymptote of the position space correlator $|x|^{-8}$ over $\vec x$ and is indicated in dashed blue. At large $\tau$, i.e. in the IR, the correlator
decays instead as the first glueball $f_0^2e^{-m_0\tau}/(2m_0)$, as indicated in dashed black.

Truncation effects affect the UV behavior, and we indicated with a red vertical dashed line, the expected validity limit of the truncated sum at $\tau = 5/m_{N_{max}}$.

\begin{figure}[!ht]
\centering
\includegraphics[width=1\textwidth]{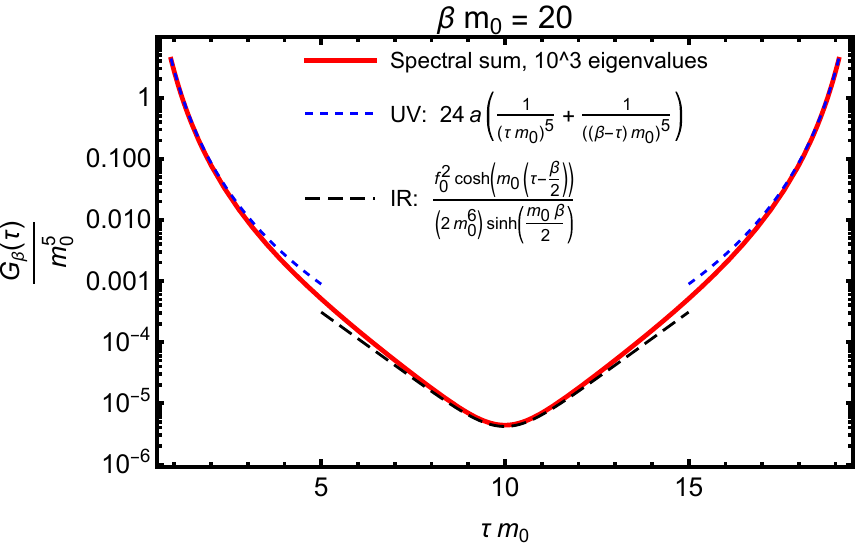}
\caption{Correlator $G_\beta(\tau)/m_0^5$ integrated over space at finite temperature $\beta m_0=20$, computed from \eqref{x12} with $N_{\max}=10^3$. The IR asymptote is the contribution of the lightest state.}
\label{fig:Gbeta}
\end{figure}

Figure~\ref{fig:Gbeta} shows the correlator integrated over space at finite temperature, for $\beta m_0=20$, obtained from \eqref{x12}. We should stress that  $\beta m_0=20$ corresponds to the temperature  $T\simeq0.45\,T_c$   \cite{data-paper} where $T_c$ is the critical temperature above which the theory deconfines. Thus for $\beta m_0=20$   the theory  is still in the confined phase. Note that \eqref{x12} is manifestly symmetric under $\tau \to \beta - \tau$.

Near $\tau = 0, \beta$, the UV asymptote is given by the small $\tau$ behavior at zero temperature and its $\tau \to \beta - \tau$ symmetric for $\tau \approx \beta$,
\be
G_{\beta}(\tau) \approx 24a\,[\tau^{-5}+(\beta-\tau)^{-5}] \label{num:UVbeta}
\ee
The IR asymptote is the $n=0$ term of \eqref{x12}.

The effect of the temperature is only visible once $\tau \approx \beta/2$, i.e. in the middle of the interval. The truncation error is however only appreciable in the UV region, $\tau \approx 0, \beta$ where the correlator is described by \eqref{num:UVbeta}.

We now compare the value of $C_6^{\mathcal{K}}$, obtained from \eqref{ct16} with $\mathcal{K}_{4}$ computed from \eqref{ct14-2}, and the value $C_6^{\text{100}}$ obtained from the sum in \eqref{sr6-i}, truncated at $N_{max} = 100$. $C_6$ has dimension of an inverse square mass, so we give instead the value rescaled by $m_0^2$. We obtain
\be
C_6^{\mathcal{K}} m_0^2 \approx -0.1590\,\qquad C_6^{100} m_0^2 \approx -0.1568 .\label{num:c6}
\ee
Since $f_n\sim n$ and $m_n^2 \sim n$, the error made by truncating the sum to $N_{max}$ in \eqref{sr6-i} is expected to be of order $1/N_{max}$. The second method finds indeed a relative error of $1.37\%$. The second method, with $f_n$ and $m_n$ fitted in the region $n \approx N_{eig}$ and extrapolated to $N_{max} = \infty$, yields a relative error with the first method of $0.05\%$.

 The results above allow us to  compare  the computation of the correlator by the two methods,  1) the holographic prescription (\ref{2pt6}) and 2) via the spectral formula + contact terms (\ref{res12}). The lessons we draw from the numerical analysis can  be summarized as follows.
\begin{itemize}
	\item Method 1 needs a UV cut-off and subtraction of divergent terms, which have to be either obtained by fitting in the UV or by holographic renormalization. In either case, one needs to control potentially large numerical errors coming from ``boring" UV (i.e. near-boundary) physics  in order to obtain the interesting non-local part of the correlator. In contrast, the spectral sum gives directly the divergence-free non-polynomial part of the correlator.
	\item  For Method 2 to be implemented numerically, the spectral formula (\ref{res12})  needs a cut-off in the number $N_{max}$ of eigenstates one is summing over. This results in a loss of accuracy at high momenta, of the order  $k^2 \gtrsim  m_{N_{max}}^2$. $N_{max}$ may be made large with little or no additional numerical cost, once the eigenvalues and the residues are well approximated by the asymptotic formula  (\ref{res14})
	\item With Method 2  one can directly obtain the correlator at finite separation in position space, via (\ref{x2}), at distances $|x| \gtrsim 1/(N_{max}^{1/2} \Lambda)$. With method 1  one has instead to perform a numerical Fourier transform on $G(k)$, which may lose accuracy at large distances.
	\item For the same reason as above, method 2 can be directly continued to the Lorentzian signature to obtain e.g. the retarded correlator in position space.
\end{itemize}
To summarize,  method 1 is more reliable to obtain the large-$k$ behavior of the correlator, while method 2 is reliable at small $k$ compared to a UV cut-off $(N_{max})^{1/2} \Lambda$. Method 2 is also preferable for  obtaining results in the Lorentzian signature and in configuration space at finite separation. This  way one can for example compare holographic results with lattice methods (at zero or finite temperature) which provide position space Euclidean correlation functions.

%
%

\section*{Acknowledgements}\label{ACKNOWL}
\addcontentsline{toc}{section}{Acknowledgements}
We thank Umut G\"ursoy, Iannis Iatrakis, Simon-Wolfgang Mages, Andreas Sch\"afer, with whom this project was initiated, and  Hank Thacker, Lawrence Yaffe and Ismail Zahed for discussion.
This project was funded in part by the In2p3 grant ``Extreme Dynamics", the ANR grant ``XtremeHolo"
(ANR project n.284452), by the H.F.R.I. Project Number: 23770  of the H.F.R.I call ``3rd Call for H.F.R.I.'s Research Projects to Support Faculty Members \& Researchers".

\appendix
\renewcommand{\theequation}{\thesection.\arabic{equation}}
\addcontentsline{toc}{section}{Appendix\label{app}}
\section*{Appendix}

\section{Calculation of the Residues}\label{app:res}

	We define the axion radial  profile $a_n(r)$ for $k^2 = -m_n^2$ from \eqref{2pt2} as the normalizable solution of the equation:
	\be
	(\mathcal{Z} a_n')' = - m_n^2 \mathcal{Z} a_n, \label{eq:an}
	\ee
	such that it  satisfies the normalization condition
	\be \label{aA-1}
	\int_0^{+\infty} dr {\cal Z}(r) |a_n(r)|^2 = 1.
	\ee
	In terms of the unit-normalized Schr\"odinger wave-function for the n-th mode, introduced in Section \ref{sec:spectrum}, we have:
	\be \label{aA-2}
	a_n =  {\cal Z}^{-1/2} \psi_n
	\ee
	We can assume without loss of generality that the wavefunctions are real.
	
	Now consider a generic momentum $k^2 \neq -m_n^2$. Multiply equation \eqref{2pt2} by $\frac{a_n}{\alpha_k}$ and subtract  equation \eqref{eq:an} times  $\mathcal{K}_k$  (defined by equation (\ref{2pt4})) to form a Wronskian, then integrate in $r$ to obtain:
	\be
	(k^2 + m_n^2) \int_{0}^{\infty} dr {\cal Z} a_n \mathcal{K}_k = \left[{\cal Z}\left(a_n \mathcal{K}_k' - a_n' \mathcal{K}_k\right)\right]_0^\infty = \Pi_n, \label{eq:wron}
	\ee
	where we have defined
	\be  \label{pin}
	\Pi_n  \equiv \lim_{r\to 0}{\cal Z}(r) a_n'(r)
	\ee
	The limit above is finite since,  as $r\to 0 $,  ${\cal Z }\sim r^{-3}$ and $a_n\sim r^4$ (it is normalizable in the UV). To obtain the last equality in (\ref{eq:wron}),      we used the fact that the terms at infinity vanish due  to IR  normalizability of both $a_n$ and ${\cal K}_k$ ;  the first term in the square bracket  gives a vanishing  contribution at $r=0$ due to the UV asymptotics of $a_n\sim r^4$, ${\cal Z} \sim r^{-3} $ and ${\cal K}_k \sim 1 + O(r^2)$;   the second  term evaluated at $r=0$  gives (\ref{pin}) due to the boundary condition ${\cal K}_k(0) = 1$.
	
	For $k$ generic, there exists a unique IR-normalizable solution to \eqref{2pt2} up to rescaling, with  non-zero source term , $a_k (r) \to \alpha_k$ as $r\to 0$. As $k^2$ approaches  one of the  poles  $-m_n^2$ of the correlator, the  source term  $\alpha_k \to 0 $ and the IR-normalizable solution to \eqref{2pt2} becomes  proportional to the function  $a_n$  solving  \eqref{eq:an}. Therefore, the function   $\mathcal{K}_k(r)  \equiv  a_k/\alpha_k$ inherits all poles of the correlator  at $k^2 = -m_n^2$. Finiteness of $\Pi_n$ in \eqref{eq:wron} implies that the pole is simple.
	
	We can expand $\mathcal{K}_k(r)$ near the pole, by writing
	\be
	\mathcal{K}_k(r) = \frac{R_n(r)}{k^2  + m_n^2} + \mathrm{reg.}, \qquad k^2 \simeq -m^2_n\label{resak}
	\ee
	where $R_n(r)$ is a finite "residue" function of $r$.
	Substituting \eqref{resak} into \eqref{2pt2}, expanding it in powers of $(k^2 + m_n^2)$ and isolating the terms linear in $1/(k^2 + m_n^2)$, we find that $R_n(r)$ satisfies the same equation as $a_n(r)$, i.e. (\ref{eq:an}).  Evaluating \eqref{resak} at the boundary $r=0$ and using  the boundary condition $\mathcal{K}_k(0) = 1$ (which is valid for any $k^2\neq -m^2_n$) we conclude that  $R_n(0) = 0$. Finally, $R_n(r)$ must be IR-normalizable, because  $\mathcal{K}_k(r)$ is.  Since  $R_n(r)$ and $a_n(r)$ obey the same second order equation  (\ref{eq:an}) with the same UV and IR boundary conditions,   they must be proportional to each other,
	\be
	\mathcal{K}_k  \sim \frac{c_n a_n(r)}{k^2 + m_n^2}.\label{eq:wron2}
	\ee
	where  $c_n$ is a  constant.
	We now substitute \eqref{eq:wron2} into equation \eqref{eq:wron} and use boundary conditions on $\mathcal{K}_k$ and \eqref{2pt4}, along with $\int {\cal Z} a_n^2= 1$ to obtain
	\be
	c_n = \Pi_n,
	\ee
	and using finally \eqref{2pt6}, comparing with \eqref{gb1} we obtain
	\be
	f_n^2 = \ell^{-3} \Pi_n^2 .
	\ee
 If $f_n = 0$, then $\Pi_n= 0$, which with $a_n(0)= 0$ implies $a_n(r)= 0$, so clearly for physical modes $f_n >0$.
	
	Finally, using the definition (\ref{aA-2}) we can rewrite the residues in terms of the unit-normalized  wavefunctions $\psi_n$: by noting that
	\be
	\Pi_n = \left[{\cal Z}^{1/2}\left(\psi'_n - {{\cal Z}' \over 2{\cal Z} }\psi_n  \right)\right]_{r=0}
	\ee	
	we arrive at the desired  result  (\ref{gb9})  (in which  we have relaxed the reality condition on $\psi$).

\section{Large-$k$ asymptotics}
\label{app:largeK}
In this appendix we review the standard holographic calculation which leads to the asymptotics (\ref{fc1}) at large $k$, and independently of the IR features of the solution.  The only assumption is that the geometry is asymptotically AdS$_5$ and that the kinetic function goes to a constant  $Y\to Y_0$ at the boundary.

The starting point is equation (\ref{2pt2})  for the bulk-to-boundary propagator ${\cal K}_k(r)$,
\be \label{large1}
\left({\cal Z}(r) {\cal K}_k'(r)\right)' - k^2 {\cal Z}(r)  {\cal K}_k(r) = 0
\ee
Close to the boundary $r=0$, ${\cal Z}(r) \simeq {\cal Z}_0 \ell^3/r^3$ and the general solution of equation (\ref{large1})  is a linear combination of Bessel functions $r^2 I_2(kr)$ and $r^2 K_2(kr)$.    Imposing the boundary condition (\ref{2pt4}) at the regulated boundary $r=\epsilon$ leads to:
\be\label{large2}
 {\cal K}_k(r) \simeq { r^2  \left[ K_2(kr) + c(k) I_2(kr)  \right] \over \epsilon^2  \left[ K_2(k\epsilon) + c(k) I_2(k\epsilon)   \right]} \qquad  \epsilon < r< r_{uv}
\ee
where   $c(k)$ is an  integration constant  fixed by regularity in the IR and  $r_{uv}>\epsilon$ defines a ``UV region'' in which the metric is  well-approximated by $AdS_5$ so that the solution of (\ref{large1})  takes the approximate form (\ref{large2})

The regularized two-point function is obtained by equation (\ref{2pt6}),
\be\label{large3}
G^{(\epsilon)}_a(k)= {\cal Z}_0 { {\cal K}_k'(\epsilon) \over \epsilon^3}
\ee
Using the small-$z$ expansions
\be
I_2(z)  = {z^2 \over 8}  + {z^4 \over  96 } + O(z^6) , \quad  K_2(z) = {2\over z^2}  - {1\over 2} + {1\over 32}\left[(3-4\gamma) z^2 - 2 z^2 \log {z^2 \over 4}\right] +   O(z^4),\label{UVBessel}
\ee
the right hand side of \ref{large3} becomes:
\be\label{large4}
{ {\cal K}_k'(\epsilon) \over \epsilon^3} =  -{k^2 \over 2\epsilon^2} - {1\over 4} k^4 \log \mu \epsilon  + {c(k) - \gamma + \log(2\mu) \over 4} k^4  - {1\over 8} k^4 \log k^2
  + O(\epsilon^2)
\ee
where  $\mu$ is an arbitrary energy scale and $\gamma$ is the Euler-Mascheroni constant. The two first terms  are quadratically and logarithmically divergent contact terms which must be renormalized. They  match the divergences of the $\Box \delta^{(4)}(x)$ and $\Box^2 \delta^{(4)}(x)$ terms discussed in Section \ref{sec:UV}.  The rest contains the part which remains finite as $\epsilon \to 0$. The first finite term proportional to $k^4$  is both IR dependent (through the constant $c(k)$) and  scheme-dependent, since it can receive contributions  from the finite local counterterm $C_4^{ct}$ in equation (\ref{UV3}).  By contrast,  the finite term $~ k^4 \log k^2$  is scheme-independent and also independent on IR physics (which is encoded in the function $c(k)$ ).

The final consideration is that  $c(k)$ is bounded for large $k$. 
To derive this fact, we start from \eqref{ct8}, and notice that it forbids positive maxima and negative minima of $\mathcal{K}_k(r)$. Therefore, using the boundary conditions \eqref{ct9}, we conclude that $\mathcal{K}_k(r)$ is monotonically decreasing from $\mathcal{K}_k(0) = 1$ to $\mathcal{K}_k(+\infty) = 0$, in particular:
\be
0< \mathcal{K}_k(r)<1. \label{boundK}
\ee
Substituting now the small $r$ expansion of $\mathcal{K}(r)$ \eqref{large2} into \eqref{boundK} and using the UV expansion of the Bessel functions \eqref{UVBessel} we find,  expanding the denominator  in small $\epsilon$, that  for any $r_0$ in the UV region  $\epsilon < r_0< r_{uv} $, we have
\be
0<\frac{k^2 r_0^2}{2} (K_2(kr_0) + c(k) I_2(kr_0)) < 1\label{boundK2},
\ee
or equivalently:
\be
-\frac{K_2(kr_0)}{I_2(kr_0)}< c(k) < \frac{2}{k^2r_0^2I_2(kr_0)} -\frac{K_2(kr_0)}{I_2(kr_0)}.\label{boundK3}
\ee
This equation is valid for any   $r_0$ in the UV region  such that \eqref{large2} remains valid.

We can then examine the large $k$ limit by taking  $kr_0$ large  and using the large-argument asymptotic of  the Bessel functions, to find
\be
|c(k)| \lesssim \frac{C}{(kr_0)^{3/2}} \exp(-k r_0)
\ee
where $C$ is a constant.

Using \eqref{large4} and the fact that $c(k)$ is bounded at large $k$ we obtain the universal result:
\be
G_a(k) \to -{{\cal Z}_0\over 8} k^4 \log \frac{k^2}{m_0^2}\qquad |k| \to +\infty \label{A6beh}
\ee

\section{Mittag-Leffler's Expansion} \label{App:ML-th}
Here we recall a classic theorem of complex analysis (see e.g. \cite{spiegel}):\\
{\bf Theorem:} Consider  a meromorphic  function $f(z)$ having an infinite number of isolated simple poles $z_n$ which accumulate at infinity, with residues $c_n$. Under the following conditions:
\begin{enumerate}
\item $f(z)$ is analytic in $z=0$;
\item $|f(z)/z| \to 0 $ as $|z| \to \infty$
\end{enumerate}
we can write the series expansion\footnote{In the standard formulation of this theorem, condition 2 is  replaced by  ``$f(z)$  is bounded as $|z| \to \infty$'', which is more stringent than the condition given above. However the proof still holds unchanged under the milder condition used here.}:
\be
f(z) = f(0) + \sum_n c_n {z  \over z_n (z-z_n) }
\ee

The result (\ref{corr7}) then follows by  applying this theorem to
\be
f(z) = {1\over z^2}\left( G_a(z) - G(0) - z G'(0) \right)
\ee
with the identifications $z=k^2$, and
\be
 c_n = {f_n^2 \over z_n^2}, \quad G_a(0) = C_0, \quad G_a'(0) = C_2 , \quad f(0) = {1\over 2} G_a''(0) = C_4.
\ee
Analyticity of $f(z)$  in $z=0$ follows from the analyticity of $G_a(k^2)$  at the origin, and condition 2 holds since
\be
{f(z) \over z} \sim {1\over z^3} z^2 \log z  \to 0 \qquad  |z|\to \infty.
\ee

\section{Some useful bulk integrals} \label{app:integral}

In this appendix, we show the validity of equation (\ref{res10}): we want to write the integrals
\be \label{In0}
I_n = \int_0^{+\infty} dr \, \psi_n(r) \Xi_4(r)
\ee
in the form of a boundary term at $r=0$.

 We will need  the eigenvalue equation for $\psi_n(r)$,
 
\be\label{ct2-a}
- \psi''_n + V \psi_n = m_n^2 \psi_n,
\ee
as well as the equations (\ref{res4}):
\be \label{res4i}
- \Xi_0'' + V \Xi_0 = 0,
\ee
\be \label{res4ii}
- \Xi_{2}'' + V \Xi_{2} = - \Xi_{0},
\ee
\be \label{res4iii}
- \Xi_{4}'' + V \Xi_{4} = - \Xi_{2} .
\ee
In all equations above, $V$ is the potential of the radial Schr\"odinger problem (\ref{gb4}).

We first use equations (\ref{ct2-a}) and (\ref{res4iii}) to write
\be \label{In1}
\psi_n = {1\over m_n^2}\left( - \psi_n'' + V \psi_n\right), \qquad V \Xi_4 = \left(\Xi_4'' - \Xi_2\right).
\ee
Using these relations in (\ref{In0}) we obtain
\be \label{In2}
I_n = {1\over m_n^2} \int_0^{+\infty} dr \left[ - \psi_n'' \Xi_4 + \psi_n \Xi_4'' - \psi_n \Xi_2 \right]
\ee
Using the relation
\be\label{In3}
\psi_n'' \Xi_4 -  \psi_n \Xi_4'' = \left(\psi_n' \Xi_4 - \psi_n\Xi_4'\right)' ,
\ee
the first two terms in (\ref{In2}) give a boundary term, which vanishes both at $r=0$ (where $\psi_n \sim r^{5/2}$ and $\Xi_4 \sim r^{5/2} \log r$, cf. equations (\ref{res1}-\ref{res2}) ) and as $r\to \infty$ where both $\psi_n$ and $\Xi_4$ are $L^2$-normalizable. Therefore, the right hand side of (\ref{In2}) reduces to:
\be \label{In4}
I_n = -{1\over m_n^2} \int_0^{+\infty} dr\,  \psi_n(r) \Xi_2(r).
\ee
Repeating the same procedure once more (the boundary terms vanish again)  leads to:
\be \label{In5}
I_n = {1\over m_n^4} \int_0^{+\infty} dr \, \psi_n(r) \Xi_0(r).
\ee
Using the same trick one last time, but now using (\ref{res4i}),  we are left with a pure boundary term:
\be \label{In6}
I_n  = -{1\over m_n^6} \int dr \left(\psi_n'' \Xi_0 - \psi_n \Xi_0''\right) =   -{1\over m_n^6} \left[\psi_n' \Xi_0 - \psi_n \Xi_0' \right]_0^{+\infty}
\ee
The expression in the square brackets vanishes at infinity, where both $\psi_n$ and $\Xi_0$ are normalizable. At $r=0$, on the other hand,  we have
\be \label{In7}
\psi_n \sim r^{5/2}, \qquad \Xi_0 \sim r^{-3/2}, \qquad r\to 0,
\ee
where the $\Xi_0$ behavior follows from the definition (\ref{res3}) together with the boundary asymptotics  (\ref{ct9}) and (\ref{top3}). From (\ref{In7}) we observe that both terms in the square brackets in (\ref{In6}) have finite non-zero values at $r=0$, leading to the desired result (\ref{res10}).

\section{WKB approximation for masses and decay constants} \label{app:WKB}
The WKB approximation is used to find the pseudoscalar glueball masses and decay constants in terms of $n$, for large $n$, \cite{IKP2}.
Near the AdS boundary, $\f\to 0$ and the potential has the form (\ref{VUV}).   The IR asymptotics of the potential determine $m_n$ and $f_n$. For definiteness,  we consider a model  with the IR asymptotics of IHQCD, as in (\ref{potential}-\ref{c1c4}), but the methods used here are easily generalized to more general (confining) asymptotics.

The corresponding background solution behaves in the IR as:
\be \label{wkb1}
e^{A(r)} \simeq e^{- {\Lambda^2 r^2}} \,\, , \,\,\, \f \simeq \sqrt{6} {\Lambda^2 r^2} \qquad r\to +\infty
\ee
where $\Lambda$ is a constant with dimension of mass.

The IR behavior of the Schr\"odinger potential (\ref{gb4})  for axion fluctuations  is
\be \label{wkb2}
V(r) \simeq 9\, \Lambda^4 r^2 
, \qquad r\to +\infty,
\ee
where we have used
\be \label{wkb3}
{\cal Z}(r) = e^{3A(r)}Y(\f(r))  \simeq e^{3 \Lambda^2 r^2} \qquad r\to +\infty.
\ee
As $r\to 0$, $A \simeq -\log r $ and $Y \to Y_0$, so that the potential behaves as
\be \label{wkb4}
V(r) \simeq {15 \over 4} {1\over r^2}, \qquad r\to 0.
\ee

As the potential (\ref{wkb2})  diverges to $+\infty$ at both large $r$ and as $r\to 0$ (where  $V\simeq 15/4 r^{-2}$), the radial Hamiltonian admits an infinite tower of  discrete eigenstates, with  eigenvalues $E = m_n^2$, $n=0 \ldots +\infty$.

Standard WKB analysis can be used for large excitation number $n$. In this regime the usual WKB quantization formulae give:
\be
{d (m_n^2) \over dn} \simeq 2 \pi \left(\int_{r_1}^{r_2} {dr \over \sqrt{m_n^2-V(r)}} \right)^{-1}\,,\qquad (n \to\infty)\,,
\label{wkbmass}
\ee
where $r_1$ and $r_2$ are turning points of the potential. For large $m_n$ these are approximately given by:
\be \label{wkb5}
r_1 \simeq \sqrt{15\over 4} {1\over m_n}, \quad r_2\simeq {m_n \over 3\,  \Lambda^2}.  
\ee
For large $n$, we can approximate $r_1 \simeq 0$ (the error we make will be at most of order $1/m_n$).  Setting $x={r \over r_2}$, the integral in \eqref{wkbmass} then becomes
\be  \label{wkbint}
\int^{r_2}_0 {dr \over \sqrt{m_n^2- 9\, \Lambda^4 r^2 }} \simeq
{r_2 \over m_n} \int^1_0 \!\!{dx \over \sqrt {1-x^2}}  \simeq {\pi \over 6 \, \Lambda^2 }. 
\ee
From \eqref{wkbmass}, we find:

\be \label{wkb6}
m_n^2\simeq 12 \, \Lambda^2 \, n. 
\ee

Next, we investigate  the large $n$ behavior of the decay constants,  which are given  in \eqref{res13}, where $\psi_n$ are the unit-normalized eigenfunctions. In the  WKB  approximation, the eigenfunctions  are given by:
\be
\psi^{WKB}_n (r)= {c_{\psi} \over  \left( m_n^2-V(r) \right)^{1 \over 4}} \cos\left(\int^r \sqrt{m_n^2-V(r)} \, dr +\theta \right) \, ,
\label{wkbpsi}
\ee
The normalization $c_\psi$   can be  determined approximately  by dropping  the sinusoidal part, which for large $n$ oscillates many times over the classically allowed region but whose amplitude is roughly constant. This gives:
\be
c_{\psi} \simeq \sqrt{2} \left(\int_{r_1}^{r_2} {dr \over \sqrt{m_n^2-V(r)}} \right)^{-{1 \over 2}}  \simeq 2\, \sqrt{3 \over \pi} \,\Lambda,
\label{cpsidef}
\ee
where we have used \eqref{wkbint} in the last equality.

To compute the residues from equation (\ref{res13}),   we need the $r\to 0$ behavior of the  normalizable  eigenfunctions.  In the UV, with the Schr\"odinger potential  given by (\ref{wkb4}), the   normalizable solutions are
\be \label{wkb7}
\psi_n(r)^{UV}=c_{uv} \sqrt{r} J_{2}(m_n r)
\ee
where $c_{uv}$ is a constant. It can be determined by matching  the two solutions  (\ref{wkbpsi}) and (\ref{wkb7})  in an intermediate region $1/m_n \ll  r \ll  1/\Lambda$, where  we can use both  the WKB  form  \eqref{wkbpsi} with  $V(r)=0$, and the form (\ref{wkb7}) evaluated for large $m_n r$:
\be
\psi_n^{UV} (r) \simeq - {c_{uv} \over \sqrt{m_n}} \sqrt{2 \over  \pi} \cos \left( m_n \, r - {\pi \over 4}\right) \, , \qquad (r \gg \epsilon)\,.
\label{tilpsi}
\ee
Comparing equations (\ref{tilpsi}) and (\ref{wkbpsi}), we find the relation
\be\label{normfact}
 c_{uv} =-\sqrt{\pi \over 2} c_{\psi} \, , \, \, \theta = -{\pi \over 4}.
\ee
The UV expansion of the wave function then reads:
\be
\tilde \psi_n(r) \simeq \Lambda \, m_n^2 \, \, r^{5/2} \, ,
\label{tilpsiuv}
\ee
and the decay constants can be evaluated from equation (\ref{res13}),
\be
f_n \simeq \, {\cal Z}_0^{1/2} \, \Lambda^3 \, n
\label{wkbfn}
\ee

\section{Triply subtracted dispersion relation for gapless theories} \label{app:gapless}

We start with the momentum space representation of a scalar correlator
\be
G(k) \equiv \int_0^{\infty} d\mu^2{\rho(\mu^2)\over k^2+\mu^2}
\label{a1}\ee
and use the identity
\be
{1\over k^2+\mu^2}=-{(k^2-m_{IR}^2)^3\over (k^2+\mu^2)(\mu^2+m_{IR}^2)^3}+{1\over \mu^2+m_{IR}^2}-{k^2-m_{IR}^2\over (\mu^2+m_{IR}^2)^2}+{(k^2-m_{IR}^2)^2\over (\mu^2+m_{IR}^2)^3}
\label{a2}\ee
to rewrite (\ref{a1}) as
\be
 G (k)=G_c(k) + G_{nl}(k)\sp G_{nl}(k)\equiv -(k^2-m_{IR}^2)^3\int_0^{\infty}d\mu^2{\r(\mu^2)\over (\mu^2+m_{IR}^2)^3(k^2+\mu^2)}
\label{a3}\ee
\be
G_c(k)\equiv A_0(k)+A_2(k)+A_4(k)
\label{a4}\ee
\be
A_0\equiv \int_0^{\infty}d\mu^2{\rho(\mu^2)\over \mu^2+m_{IR}^2}
\sp
A_2\equiv -(k^2-m_{IR}^2)\int_0^{\infty}d\mu^2{\rho(\mu^2)\over (\mu^2+m_{IR}^2)^2}
\label{a5}\ee
\be
A_4\equiv (k^2-m_{IR}^2)^2\int_0^{\infty}d\mu^2{\rho(\mu^2)\over (\mu^2+m_{IR}^2)^3}
\label{a6}\ee

As in the UV the theory is a CFT$_4$, we expect that
\be
\rho(\mu^2)\simeq c^{UV}_0\mu^4+c^{UV}_2\mu^2+c^{UV}_4+\cdots\sp \mu^2\to \infty
\label{a7}\ee
we find that $G_{nl}(k)$ is UV finite but $A_{0,2,4}$ are UV divergent. We introduce a cutoff and define the regularized correlator as
\be
 G^{reg}(\Lambda,k)= G_{c}^{reg}(k) + G_{nl}^{reg}(k) =  A^{reg}_0(k) + A^{reg}_2(k) + A^{reg}_4(k) + G_{nl}^{reg}(k)
 \label{a8}\ee
 with
 \be
A^{reg}_0\equiv \int_0^{\Lambda^2}d\mu^2{\rho(\mu^2)\over \mu^2+m_{IR}^2}
\sp
A^{reg}_2\equiv -(k^2-m_{IR}^2)\int_0^{\Lambda^2}d\mu^2{\rho(\mu^2)\over (\mu^2+m_{IR}^2)^2}
\label{a9}\ee
\be
A^{reg}_4\equiv (k^2-m_{IR}^2)^2\int_0^{\Lambda^2}d\mu^2{\rho(\mu^2)\over (\mu^2+m_{IR}^2)^3}
\label{a10}\ee
\be
G_{nl}^{reg} \equiv  -(k^2-m_{IR}^2)^3\int_0^{\Lambda^2}d\mu^2{\r(\mu^2)\over (\mu^2+m_{IR}^2)^3(k^2+\mu^2)}
\ee
Note that $G^{reg}$ satisfies
$${\pa G^{reg}\over \pa m_{IR}}=0$$
 by construction. If the correlator has a mass gap, then $m_{IR}$ can be set to zero from the beginning. If the correlator is gapless, then a non-zero $m_{IR}$ is important for its definition.

We obtain for large $\Lambda$
\be
A^{reg}_4=(k^2-m_{IR}^2)^2\left[c^{UV}_0\log{\Lambda^2\over m^2_{IR}}+regular\right]
\label{a11}\ee
\be
A^{reg}_2=-(k^2-m_{IR}^2)\left[c^{UV}_0\Lambda^2-\left(2c^{UV}_0m_{IR}^2-c^{UV}_2\right)\log{\Lambda^2\over m_{IR}^2}+regular\right]
\label{a13}\ee
\be
A^{reg}_0={c_0^{UV}\over 2}\Lambda^4+(c^{UV}_2-c^{UV}_0 m_{IR}^2)\Lambda^2+\left(c_0^{UV}m_{IR}^4-c_2^{UV}m_{IR}^2+c_{4}^{UV}\right)\log{\Lambda^2\over m_{IR}^2}
\label{a14}\ee
Combining all the mixing between $\Lambda$ and $m_{IR}$ cancels and we obtain
\be
G^{reg}(k)={c_0^{UV}\over 2}\Lambda^4+c_2^{UV}\Lambda^2-c_{0}^{UV}k^2\Lambda^2+\left(c_{0}^{UV}k^4-c_{2}^{UV}k^2+c_{4}^{UV}\right)\log{\Lambda^2}+regular
\label{a15}\ee
We may now define the renormalized correlator by subtracting the UV divergences
\be
G^{ren}(k)=\lim_{\Lambda\to \infty}\left[G^{reg}(\Lambda,k)-{c_0^{UV}\over 2}\Lambda^4-c_2^{UV}\Lambda^2+c_{0}^{UV}k^2\Lambda^2-c_{0}^{UV}k^4\log{\Lambda^2\over m_0^2}+\right.
\label{a16}\ee
$$\left.
+c_{2}^{UV}k^2\log{\Lambda^2\over m_2^2}-c_{4}^{UV}\log{\Lambda^2\over m_4^2}\right]
$$
If all $c_{0,2,4}^{UV}$ are non-zero, then there are three scheme dependent coefficients, $m_{0,2,4}$ that enter in the definition of the renormalized correlator.
Note that as the counterterms are $m_{IR}$ independent, the renormalized correlator still satisfies
\be
{\pa G^{ren}(k)\over \pa m_{IR}}=0
\label{a17}\ee

Consider a CFT with $\rho=c\mu^4$.
Then we can compute all quantities of interest.
\be
A_4=c(k^2-m_{IR}^2)^2\left[-{1\over 2}{3\Lambda^4+2m_{IR}^2\Lambda^2\over (\Lambda^2+m_{IR}^2)^2}+\log{\Lambda^2+m_{IR}^2\over m_{IR}^2}\right]
\label{a18}\ee
\be
A_2=-c(k^2-m_{IR}^2)\left[{\Lambda^4+2m_{IR}^2\Lambda^2\over \Lambda^2+m_{IR}^2}-2m_{IR}^2\log{\Lambda^2+m_{IR}^2\over m_{IR}^2}\right]
\label{a19}\ee
\be
A_0=c\left[{\Lambda^4\over 2}-m_{IR}^2\Lambda^2+m_{IR}^4\log{\Lambda^2+m_{IR}^2\over m_{IR}^2}\right]
\label{a20}\ee

We now define and compute the renormalized correlator
\be
G^{ren}(k)=\lim_{\Lambda\to \infty}\left[G_c^{reg}(\Lambda,k)-{c\over 2}\Lambda^4+c k^2\Lambda^2-c k^4\log{\Lambda^2\over m_0^2}\right]+G_{nl}(k)
\label{a21}\ee
$$
=c\left[-{3\over 2}k^4+2k^2m_{IR}^2-{m_{IR}^4\over 2}+k^4\log{m_0^2\over m_{IR}^2}\right]+G_{nl}(k)
$$
with
\be
G_{nl}(k)=-(k^2-m_{IR}^2)^3\int_0^{\infty}d\mu^2{\r(\mu^2)\over (\mu^2+m_{IR}^2)^3(k^2+\mu^2)}=
\label{a22}\ee
$$
=c\left[{3\over 2}k^4-2k^2m_{IR}^2+{m^4_{IR}\over 2}-k^4\log{k^2\over m_{IR}^2}\right]
$$

Substituting (\ref{a22}) into (\ref{a21}) we finally obtain
\be
 G^{ren}(k)=-ck^4\log{k^2\over  m_0^2 }
\label{a23} \ee

 On the other hand we have in real space
 \be
 G(x)={1\over |x|^8}
 \label{a24}\ee
 with Fourier transform
 \be
 \tilde G(a,k)\equiv \int d^4x {e^{ik\cdot x}\over (|x|^2+a^2)^4}={\pi^2\over 12}k^4{K_2(ak)\over (ak)^2}=
 \label{a25}\ee
 $$
 ={\pi^2\over 12}k^4\left[{2\over (ak)^4}-{1\over 2(ak)^2}+{1\over 32}\left(3-4\gamma-4\log{ak\over 2}\right)+{\cal O}(a)\right]
 $$

 We renormalize to obtain a finite Fourier transform
 \be
  \tilde G^{ren}(k)\equiv \lim_{a\to 0}\left[
 \tilde G(a,k)-{\pi^2\over 12}\left({2\over a^4}-{k^2\over 2a^2}-{k^4\over 8}\log{(a m)}\right)\right]
\label{a26}\ee
$$
=-{\pi^2\over 12\cdot 16}k^4\log{k^2\over m^2}+{\pi^2 k^4\over 12 \cdot 32}(3-4\gamma+4\log 2)
$$
in agreement with (\ref{a23}).

\addcontentsline{toc}{section}{References}

\end{document}